\documentclass{llncs-techreport}
\ifdefined\pdfminorversion\pdfminorversion=7\relax\fi

\usepackage{silence}
\PassOptionsToPackage{hyphens}{url}
\usepackage[T1]{fontenc}
\usepackage[english]{babel}
\usepackage{amsmath,amssymb}
\usepackage{mathtools}
\usepackage[bb=boondox]{mathalfa}
\usepackage{mleftright}
\mleftright
\usepackage{xcolor}
\definecolor{blue}{HTML}{4169E3}
\usepackage{graphicx}
\usepackage{wrapfig}
\usepackage{needspace}
\makeatletter
\newlength{\wrapclearance}
\newcommand{\finishwrap}{\par
  \ifnum\c@WF@wrappedlines>1
    \begingroup
      \wrapclearance=\baselineskip
      \multiply\wrapclearance by \c@WF@wrappedlines
      \advance\wrapclearance by -\baselineskip
      \vspace*{\wrapclearance}\endgroup
  \fi
  \WFclear
}
\makeatother

\usepackage{caption}
\allowdisplaybreaks[1]
\usepackage{booktabs}
\usepackage[linesnumbered,noend]{algorithm2e}
\usepackage[activate={true,nocompatibility},final,protrusion=true,expansion=true]{microtype}
\microtypesetup{tracking=true,stretch=20,shrink=20,step=1}
\makeatletter\@secpenalty=-250\makeatother
\usepackage[breaklinks,colorlinks=true,linkcolor=black,citecolor=black,urlcolor=blue]{hyperref}
\usepackage[capitalize,noabbrev]{cleveref}

\hypersetup{
  bookmarksdepth=2,
  bookmarksnumbered=true,
  pdftitle={From Inference Accuracy to Closed-Loop Safety: Designing Learning-Enabled Edge/Cloud Cyber-Physical Systems},
  pdfauthor={Prateek Ganguli, Tingan Zhu, Cem Baykal, and Samarjit Chakraborty}
}
\begin{document}
\title{From Inference Accuracy to Closed-Loop Safety: \\ Designing Learning-Enabled Edge/Cloud Cyber-Physical Systems}
\author{Prateek Ganguli$^*$ \and Tingan Zhu$^*$ \and Cem Baykal$^*$ \and Samarjit Chakraborty$^{*\dagger}$}
\authorrunning{P. Ganguli et al.}
\institute{$^*$The University of North Carolina at Chapel Hill, USA\\ $^\dagger$TUM Institute for Advanced Study, Germany \\
\email{\{pganguli,tingan,cembay,samarjit\}@cs.unc.edu}}
\maketitle
\pagestyle{plain}
\thispagestyle{plain}

\begin{abstract}
  A vehicle approaching a bend can steer using a local estimate of its heading or wait for a more accurate estimate from the cloud. By the time the reply arrives, the vehicle may already have begun to turn. This example raises three questions for cyber-physical systems that use machine learning for perception. How do errors and delays affect closed-loop safety? How should a controller combine estimates that arrive at different times? When is a cloud request worth its communication cost? To address the first question, we model admissible sequences of deadline hits and misses with finite automata and bound the deviation from a nominal trajectory over a specified horizon. For bounded estimation errors, we propagate sets of possible states through the feedback dynamics using zonotopes. The diameter of a reachable set measures the spread of outcomes, while containment in the admissible region provides a safety test. Sensitivity analysis identifies the state components for which more accurate perception would most reduce uncertainty in the controlled output. To use asynchronous estimates, we derive models that account for how long each command acts on the plant within a sampling period. Augmenting the state with past commands allows us to design linear quadratic feedback for different arrival orders. A second approach predicts the current state from an earlier cloud estimate and the intervening control inputs. A best linear unbiased estimator then combines this prediction with the edge estimate, accounting for correlations between their errors. Finally, we study periodic requests, probabilistic policies that respond to changes in perception and control signals, and a reinforcement learning policy that uses sensitivity information to guide early exploration. Local feedback continues between requests, and the age of each cloud estimate affects how much weight it receives. In F1Tenth lane-following simulations, sensitivity-guided learning reduced the mean of the maximum cross-track errors per run by \(28\%\) with no added delay and \(20\%\) with \(100\,\mathrm{ms}\) of added delay relative to training without the sensitivity prior.

\end{abstract}

\section{Introduction} \label{sec:intro}

Machine learning increasingly supplies the information on which a cyber-physical system (CPS) bases its control decisions. An autonomous vehicle, for example, must estimate its position, orientation, and surroundings before deciding how to steer or accelerate. Some quantities can be measured directly, while others must be inferred from camera images, LiDAR scans, or other high-dimensional sensor data. A deep neural network (DNN) can perform this inference and provide the state estimates used by a feedback controller. The resulting closed loop contains both a learned perception component and a physical plant. In this loop, estimation errors affect control inputs, those inputs change the plant's motion, and the motion determines the observations available at the next control step. Understanding the behavior of such a system therefore requires following the consequences of perception decisions through the entire loop.

The implementation of perception is an essential part of this problem. A compact DNN can execute on an embedded computer close to the plant, referred to here as the \emph{edge}. Its output is available quickly, but limited computation and memory may restrict its estimation accuracy. A larger DNN running on a remote server, referred to as the \emph{cloud}, can provide a more accurate estimate at the cost of additional inference and communication delay. These alternatives offer different combinations of accuracy and timeliness. In particular, an estimate that is accurate for the sensor measurement from which it was computed may already be outdated when it reaches the controller. The plant continues to move while the measurement is transmitted and processed.

Consider a vehicle entering a bend. A local perception model may detect the changing heading promptly but with substantial noise, whereas a cloud model may return a more precise estimate of the heading several control periods earlier. Applying the latter estimate as though it described the present can produce an inappropriate steering command. Conversely, relying entirely on the local estimate discards information that could help correct accumulated tracking error. The useful question is consequently how much each estimate contributes to the current control decision, taking account of its uncertainty, its age, and the plant dynamics. This question also explains why increasing prediction accuracy or reducing inference latency in isolation need not produce the best physical behavior.

Several design choices determine that behavior jointly. The sampling period sets how often the controller can react. The DNN architecture and execution platform determine the accuracy and latency of perception. The controller determines how estimation errors influence the plant, and the cloud invocation policy determines when additional information becomes available. These choices also compete for processor time, network bandwidth, and energy. Their effects depend on the operating conditions and on which state component is being estimated. For example, an error in heading can cause lateral position error to accumulate as a vehicle moves, making the quality of that estimate consequential beyond the instant at which it is used. Similarly, several unavailable updates in succession can have a different effect from the same number of unavailable updates spread over time. A design method must therefore relate both the magnitude and the temporal pattern of implementation imperfections to the controlled trajectory.

This paper develops a co-design perspective on these dependencies. The overall objective is to use computation and communication effectively while maintaining acceptable physical behavior. How can we quantify the effects of estimation errors and delays? How should a controller use asynchronous edge and cloud estimates? When is an additional cloud query worth making? The techniques presented for these questions provide complementary tools for evaluating and constructing an edge--cloud implementation. Their connections are particularly useful when a model or scheduling choice that appears attractive at one layer has an unexpected effect at another.

\paragraph{Quantifying the physical effects of imperfect implementation.}
The first question requires criteria that express what matters to the application. Average tracking error is useful for assessing typical performance, but an average can conceal a short excursion outside a permissible region. We therefore introduce two complementary system-level metrics. \emph{Maximum trajectory deviation} measures the largest departure from a nominal path and can be compared with an application-specific allowance, such as the available lateral clearance on a track. \emph{Reachable-set diameter} measures the spread of possible states when the controller receives estimates with bounded error. This second measure captures variability across executions. To assess safety, we also need to know where the reachable set lies, since even a tight cluster of states can fall outside the admissible region.

Different analytical tools expose the causes of these deviations. Finite automata represent permitted sequences of deadline hits and misses, including weakly-hard constraints that limit misses within windows of consecutive control periods. Given the controller's response to a missed deadline, the \textsc{BoundedRuns} approach bounds trajectory deviation over the admitted timing patterns and a specified horizon~\cite{hobbs2022safety}. For estimation uncertainty, zonotope-based reachability propagates a compact set of possible errors through the closed-loop dynamics. Sensitivity analysis then identifies the error directions or state components that have the greatest effect on the resulting spread~\cite{xu2024gpu,ghosh2025fast}. This information can guide the allocation of larger perception models and computational resources to the estimates for which increased accuracy is most beneficial. The analysis thus helps translate a physical requirement into priorities for implementation.

\paragraph{Combining accurate and timely information.}
The second question concerns how the controller should use two estimates that describe different instants and have different uncertainties. The architecture considered here runs independent edge and cloud models, allowing local feedback to continue while a cloud result is pending. One approach combines the control inputs derived from these models. Augmented state-space descriptions retain the delayed information needed to model the closed loop and support linear quadratic regulator (LQR) design~\cite{ganguli2025trading,zhu2025controllers}. The relevant model depends on whether the cloud result arrives within a sampling period or spans several periods, and, in the latter case, on whether an old cloud result arrives before or after the current edge result. Accounting for this ordering matters because it determines which input acts on the plant during each part of the period.

A complementary approach combines the \emph{state estimates} before computing the control input. A plant model and the known applied inputs first propagate the delayed cloud estimate to the current time. The uncertainty of this prediction is propagated as well, since an old estimate does not retain its original reliability simply because it was initially accurate. A Best Linear Unbiased Estimator (BLUE) then combines the predicted cloud estimate with the current edge estimate using their covariance and cross-covariance. Accounting for correlation is relevant even when the inference pipelines execute independently, because their errors can share causes in the sensor observations. This formulation separates the fusion calculation from the downstream feedback law. Together, the controller-level and estimate-level approaches illustrate two ways to exploit complementary information while respecting its timing.

\paragraph{Deciding when to invoke the cloud.}
The third question arises once local feedback and a method for using cloud information are available. A new cloud query consumes resources, but its benefit depends on the current motion, the quality of local perception, and how much the previously received cloud information has aged. During a slowly changing part of a trajectory, another query may add little useful information. During a rapid change, a new estimate may be more valuable. Moreover, a query issued now influences a future control decision only after its result returns. Choosing a call time therefore requires reasoning about both present conditions and the delayed consequences of obtaining better information.

We examine this decision through policies of increasing adaptivity. Fixed-period subsampling provides a simple baseline for studying the relationship between query frequency and tracking error. Probabilistic policies allow the call rate to be adjusted and can incorporate guards against long gaps between requests. The Shift-Response Policy further changes the invocation probability in response to normalized changes in edge perception features and control commands. Reinforcement learning (RL) makes the decision state dependent by learning when, and for which perception channel, a cloud query improves subsequent tracking. To guide early exploration, the learning method uses an annealed reward bonus derived from the sensitivity of physical behavior to estimation error. Estimate age and age-dependent blending account for the decreasing usefulness of held cloud information. The local feedback loop continues to operate between queries, so omitting a cloud call is distinct from failing to execute a control update.

The F1Tenth autonomous-racing benchmark~\cite{okelly2019f1tenth} provides a common application for illustrating these design choices. The evaluations cover speed regulation and path tracking under different perception, controller, and invocation configurations. For example, the RL simulations show a 20--28\% reduction in mean maximum cross-track error when accuracy-sensitivity information guides training, relative to learning without that prior. Such comparisons demonstrate the potential value of relating resource decisions to physical behavior. They complement the analytical bounds obtained under explicit timing and uncertainty assumptions. Establishing those bounds for an arbitrary adaptive calling policy requires an additional connection between the policy's update patterns and the safety model. Keeping this distinction clear allows the paper to explain both the available techniques and the remaining steps toward a fully integrated design and assurance process.

\subsection{Related Work} \label{ssec:related}

ML/CPS co-design for edge--cloud implementations brings together control theory, real-time systems, learning-enabled perception, and distributed inference. Each area contributes a different part of the reasoning needed to connect an implementation decision to its physical consequences. Control theory explains how estimation errors and delayed inputs affect the plant. Real-time analysis characterizes when information and computation become available. Machine learning and distributed computing supply alternatives with different accuracy and resource requirements. The discussion below follows these connections. It first considers the foundations for modeling and assessing the closed loop, then the implementation choices that shape its behavior, and finally the use of remote computation within that loop. This organization places the safety analysis in \cref{sec:safety}, the controller and estimation designs in \cref{sec:eccontroller}, and the selective cloud invocation strategies in \cref{sec:calling} within a shared design problem.

\paragraph{Control, delay compensation, and state estimation.}
Standard feedback and optimal-control methods provide the foundation for the plant models and LQR designs used here~\cite{astrom2008feedback,lewis_optimal_2012}. Robust and adaptive control methods address uncertainty in those models~\cite{LWRAC24}. Distributed-control studies characterize permissible signal delays and exploit flexible timing when designing controllers~\cite{goswami2014relaxing,goswami2013characterizing,goswami2011co-design}. Buffering past states or control inputs converts a delayed system into an augmented state-space model, as used in \cref{ssec:hybrid-control}. Delay-aware robust control for autonomous driving further illustrates the importance of incorporating latency into the control problem~\cite{kalaria2024delay-aware}. Switched-system models provide a related framework when the active controller or timing mode changes~\cite{liberzon_switching_2003}.

These connections are useful because a cloud estimate usually describes the state at the time its sensor data were acquired, whereas a control action affects the plant when that action is applied. The intervening evolution must therefore appear in the model. State augmentation makes the required history part of the state used for design, allowing familiar feedback methods to account for that history rather than treating an old estimate as a current measurement.

Delayed measurements also affect estimation uncertainty~\cite{angioni2019effect}. Predictor-based continuous-discrete observers~\cite{sun2023sampled-data}, robust impulsive observers~\cite{jaramillo2021robust}, and Gaussian-process-assisted output-feedback design~\cite{ma2023high-gain} address sampled measurements or uncertain nonlinear dynamics. These approaches concern how to reconstruct a useful state estimate from imperfect observations.

Deployment complicates state estimation because the most accurate estimate may arrive several periods after the local estimate. The BLUE formulation in \cref{ssec:blue} addresses this issue by propagating the delayed cloud estimate and combining it with the current edge estimate before applying feedback. Its covariance-based weighting expresses how much confidence to place in each estimate after propagation. Even when separate networks process related observations, their errors can be correlated. The fusion rule must account for the information they share. This statistical treatment complements the bounded-error models used for reachability analysis. A covariance description and a deterministic error bound support different kinds of conclusions.

\paragraph{Reachability and quantitative safety.}
Set-based reachability characterizes possible system evolutions under initial-state and input uncertainty~\cite{althoff2021set}. Zonotope propagation and reachable-set computation for linear systems~\cite{girard2005reachability,girard2006compute}, together with tools such as JuliaReach~\cite{bogomolov2019juliareach}, provide computational foundations for such analysis. Robust reachable-set computation and sensitivity to perturbations in the dynamics extend this reasoning to uncertain system matrices~\cite{ghosh2019robust,ghosh2021robustness}. Control barrier functions offer a complementary approach based on maintaining forward invariance of a safe set~\cite{ames2019control}.

In this paper, maximum trajectory deviation and reachable-set diameter quantify the effects of timing and estimation imperfections. Their interpretation depends on the nominal trajectory and admissible physical region. The distinction between a trajectory and a reachable set is helpful here. A simulated trajectory shows one evolution, whereas a reachable set encloses the states that can arise under the modeled uncertainty. Zonotopes provide a compact representation of that enclosure that can be propagated through linear dynamics. A deviation bound can be compared with the clearance around a nominal path, while a reachable set can be checked against an admissible region. Its diameter summarizes uncertainty-induced spread, but a small diameter alone does not establish that the set is located inside that region. These distinctions clarify how the quantitative metrics of \cref{sec:safety} support a safety argument. Classical electrical and mechanical models~\cite{gabel_signals_1991,tilbury_control_nodate}, steering models with controller delay~\cite{murphy1994analysis}, and cruise-control models~\cite{osman2009modelling} illustrate the range of plants to which control and safety analyses can be applied.

\paragraph{Resource-aware control and architecture co-design.}
Automotive CPS tutorials and design studies emphasize the coupling between physical dynamics and implementation resources~\cite{chakraborty2016automotive,goswami2012challenges,wanli2016resource-aware,maldonado2019exploiting}. Resource limitations include processor availability~\cite{chang2018os-aware}, communication opportunities~\cite{voit2012adaptive1}, and memory or cache interference~\cite{chang2017memory-aware,chang2018cache-aware}. Control and architecture co-design therefore optimizes controller parameters together with task schedules, communication allocations, and platform configurations~\cite{annaswamy2013arbitrated,goswami2011co-design,goswami2011re-engineering,roy2018semantics-preserving}. Automated synthesis from joint specifications and multirate controller design make these dependencies explicit~\cite{roy2016automated,goswami2013multirate}, while tool integration connects controller requirements to architecture models~\cite{roy2021tool,waszecki2013how}. Lifetime effects, including processor and battery aging, introduce further reasons to adapt the controller and resource allocation jointly~\cite{chang2014battery-,chang2015reliable}.

Communication-centric co-design has been developed extensively for FlexRay and hybrid time/event-triggered architectures. Examples include constraint-driven synthesis~\cite{schneider2011constraint-driven}, joint control and network optimization~\cite{roy2016multi-objective,voit2012adaptive2}, switch scheduling~\cite{lukasiewycz2011flexray}, and timing analysis for hybrid protocols~\cite{masrur2012timing}. Schedule synthesis, extensibility analysis, and reconfigurable middleware support these designs~\cite{schneider2010optimized,schneider2014quantifying,majumdar2015reconfigurable}.

Perception introduces another dependence on implementation. Allocating more computation can improve an estimate while delaying its availability to the controller. For example, a larger network may need a longer control period on the edge or a communication round trip when placed in the cloud. Either change can alter the benefit obtained from its lower prediction error. The sensitivity analysis in \cref{ssec:sensitivity} helps identify where additional resources would be most useful by relating a reduction in estimation error to the resulting change in a physical performance metric. The cloud-calling policies extend the allocation decision over time by asking when additional inference is useful.

\paragraph{Model-based development and architectural evolution.}
Broader CPS development methods connect modeling, verification, and implementation across abstraction levels~\cite{roy2018waterfall,chang2016model-based,goswami2013model-based}. Related work models state dependencies in streaming applications~\cite{bouillard2009lightweight} and integrates multiple control applications on shared automotive platforms~\cite{minaeva2021control}. Evolving software specifications~\cite{ramesh2017specification}, uncertain future platform requirements~\cite{mundhenk2017dynamic}, variant management~\cite{sagstetter2016multischedule}, and extensible communication schedules~\cite{schneider2011quantification} all require reasoning beyond a single fixed implementation. These methods provide useful context for deploying the paper's designs within larger systems, where a change in one perception workload may alter the timing available to several control loops.

A controller evaluated with a particular delay and error model remains connected to those implementation assumptions when the platform evolves. Replacing a network, changing a shared accelerator allocation, or moving inference to another server can therefore require revisiting the closed-loop analysis. The explicit delay and uncertainty parameters used here provide a basis for identifying which assumptions need to be checked again after such a change.

\paragraph{Timing analysis and real-time scheduling.}
Timing analysis supplies the execution and communication bounds on which controller implementation models depend. Relevant methods cover buffer-constrained streaming~\cite{maxiaguine2004rate}, mixed time/event-triggered systems and retransmissions~\cite{phan2009timing,masrur2011schedulability}, FlexRay networks~\cite{hagiescu2007performance}, and CAN gateways~\cite{xie2020real-time}. For shared Ethernet buses, timed automata and model checking can bound the time a node waits to transmit under the physical layer collision avoidance protocol of 10BASE-T1S~\cite{xu2026timing}. This waiting time contributes to the age of the measurement at the controller. Control-software studies examine timing on multiprocessors, elastic resources, and automotive architectures~\cite{ju2010timing,balszun2017effectively,zhang2014timing}. Worst-case execution-time analysis includes separated cache/path analysis~\cite{theiling2000fast} and model-checking-based estimation and debugging~\cite{metta2016tic,becker2018scalable}. Related debugging techniques address Esterel specifications~\cite{JuHRC08} and FPGA-accelerated real-time systems~\cite{geier2020debugging}.

Scheduling work provides complementary implementation mechanisms, including conditional-task analysis~\cite{chakraborty2001complexity}, streaming task models~\cite{chakraborty2005new}, modular distributed scheduling~\cite{lukasiewycz2012modular}, hierarchical and mixed-criticality scheduling~\cite{voit2010optimizing,schneider2013multi-layered}, and priority assignment~\cite{lukasiewycz2013priority}. Energy-aware scheduling adds an explicit resource-cost objective~\cite{maxiaguine2005dvs}. Protocol-specific techniques address FlexRay message policies and asynchronous scheduling~\cite{mundhenk2014policy-based,sagstetter2017generalized}, schedule integration~\cite{sagstetter2014schedule}, and service-oriented in-vehicle communication~\cite{fraccaroli2023timing}. Data-refresh semantics, distributed-control schedulability analysis, and CPS timing debugging connect these mechanisms to control behavior~\cite{phan2010modeling,chakraborty2011timing,roy2021timing}. Virtual-machine-based services and scheduling~\cite{masrur2010vm-based,masrur2011designing}, together with criticality-aware allocation~\cite{roy2020goodspread}, help manage interference between workloads.

The timing requirements of a control task also depend on the dynamics of the machine it controls. In industrial automation, those dynamics can guide scheduling decisions and the iterative validation of the resulting implementation~\cite{turco2026machine}. A similar question arises for edge--cloud perception. If a faster network link delivers an estimate just before the next control update, the controller can use it a full period earlier. The same reduction in transmission time may have little effect if the estimate still misses that update. Evaluating a timing improvement therefore requires knowing when the controller acts on each result.

\paragraph{Weakly-hard timing and safety-aware schedules.}
Weakly-hard real-time models permit specified patterns of deadline misses, including the requirement that at least \(m\) of every \(k\) consecutive deadlines be met~\cite{bernat2001weakly,hamdaoui1995dynamic}. Their connection to control performance and stability has been studied through weakly-hard controller design and consecutive-miss constraints~\cite{pazzaglia2018weakly,vreman2022weaklyhard,maggio2020control-system}.

The pattern matters because several consecutive missed updates can have a different physical effect from the same number of misses separated by successful updates. An automaton can record enough history to distinguish these possibilities and admit only the sequences allowed by a timing requirement. In \cref{ssec:deviation}, this representation links a discrete description of implementation behavior to a bound on plant trajectories over a specified horizon. Fault-tolerant controller design provides a related perspective on maintaining acceptable physical behavior despite implementation failures~\cite{ghosh2018design}. Safety analysis under platform timing uncertainty~\cite{hobbs2022safety} bounds trajectory deviation over admissible timing patterns. \Cref{ssec:deviation} reviews this approach. Statistical hypothesis testing offers another way to assess controller implementations~\cite{ghosh2022statistical}, while schedule-induced safety checking and time-stamped event-count automata connect implementation traces to control properties~\cite{yeolekar2022checking,kauer2013formal}.

Schedule synthesis can exploit these tolerances to improve resource use while preserving a specified safety requirement~\cite{xu2023safety-aware1,xu2023safety-aware2}. Statistical methods reduce the analysis burden in schedule synthesis~\cite{xu2023statistical} and controller verification~\cite{ghosh2024statistical}, and scheduler patch synthesis repairs detected control-safety violations~\cite{yeolekar2025repairing}.

When control tasks enter or leave a system, a fixed schedule may have to be recomputed. A model-free reinforcement learning policy can adapt the schedule using a quantitative measure of control safety to guide its decisions~\cite{ganguli2026scheduling}. In \cref{ssec:rl}, the decision concerns a request for an additional estimate. The edge controller continues to issue commands between requests. Thus a skipped query and a missed control deadline have different effects on the actuator. Even a bound on the number of consecutive skipped queries only limits the time between requests. Bounding the age of the information also requires a bound on delivery time.

\paragraph{Reliability, safety assurance, and security.}
Virtual prototypes, cross-layer testing, and X-in-the-loop evaluation provide established methods for assessing embedded implementations~\cite{oetjens2014safety,broy2011cross-layer,tibba2016testing}. Reliability studies span devices, architecture, and software~\cite{georgakos2013reliability}. Other methods address aging-aware schedulability~\cite{masrur2012schedulability}, control on unreliable hardware~\cite{goswami2014fault-tolerant}, fault-tolerant synthesis and verification~\cite{kauer2014fault-tolerant}, and decentralized fault diagnosis~\cite{waszecki2015decentralized}. The services available to control software depend on choices in electric-vehicle system design~\cite{lukasiewycz2013system}, heterogeneous ECU networks~\cite{gla2009designing}, joint architecture/schedule optimization~\cite{lukasiewycz2012concurrent}, Ethernet analysis and gateways~\cite{schneider2013compositional,shreejith2017vega}, and hybrid in-vehicle networks~\cite{roy2017hybrid}.

Security introduces additional requirements on those services. Relevant work examines automotive attack surfaces~\cite{sagstetter2013security}, lightweight authentication~\cite{mundhenk2015lightweight}, probabilistic security verification~\cite{mundhenk2015security}, distributed monitoring~\cite{waszecki2017automotive}, intrusion detection~\cite{zhao2022can}, and security/control co-design under weakly-hard constraints~\cite{liang2019security-driven}.

For autonomous systems that use learned components, certification must account for the interaction of safety, security and reliability across the sensing, computation and actuation paths~\cite{ranjbar2026dependability}. Consider a controller that accepts a time-stamped estimate from the cloud. A trajectory bound derived under assumptions about estimation error and delay applies only if the received value and its time stamp satisfy those assumptions. The calculation alone cannot establish the authenticity of either. An assurance argument must therefore identify which faults the analysis covers and how the implementation detects or prevents other faults that could invalidate the bound.

\paragraph{Learning-enabled perception and system-level design.}
Learning-enabled autonomy creates new interactions between perception and control, as highlighted in work on software-defined vehicles~\cite{bordoloi2023autonomy-driven}. Image-based automotive functions and aerial-image-based vehicle localization illustrate relevant perception tasks~\cite{scharfenberger2012robust,kruber2020vehicle}. Efficient visual data acquisition~\cite{geier2016gige}, predictable vision processing~\cite{balszun2020predictable,amert2021timing-predictable}, and perception-aware controller synthesis~\cite{hobbs2021perception} address the timing of these pipelines. Bounding perception-network uncertainty provides a basis for reasoning about its downstream effects~\cite{wang2021bounding}.

Cross-layer performance and certification analysis~\cite{chakraborty2019cross-layer}, quantitative safety-driven co-synthesis~\cite{hobbs2024quantitative} and the design of imperfect CPS~\cite{chakraborty2025designing} relate implementation choices to physical requirements. In a vehicle with several perception networks, one such choice is how to divide a fixed computational budget among them. Network sizing can use the sensitivity of the vehicle's trajectory to errors in individual state estimates~\cite{xu2024poster,zhu2025safety-driven}. When the networks share a GPU, the partition assigned to each network also constrains how large it can be and still finish on time~\cite{xu2024gpu}.

The same physical objective can guide decisions within a network. Controller-aware pruning uses the effect of pruning on closed-loop behavior to decide how much of a perception network can be removed~\cite{chen2026pruning}. Trajectory-driven neural architecture search uses the motion of the controlled system to evaluate candidate architectures~\cite{cortright2026nas}. Both decisions form part of the broader problem of designing perception models and computing platforms together to meet physical safety requirements~\cite{chakraborty2026perception}. For example, a small heading error can accumulate into a substantial lateral displacement as a vehicle moves. \Cref{ssec:sensitivity} explains how to quantify this effect. \Cref{ssec:rl} uses a related calculation to guide the choice of which estimate to request from the cloud.

\paragraph{Efficient DNN architectures and deployment platforms.}
Surveys of edge-assisted CPS and evolutionary neural architecture search describe the implementation design space~\cite{cao2021survey,liu2023survey}. MobileNets and MobileNetV3 target efficient inference~\cite{ghoward2017mobilenets,howard2019searching}. EfficientNet, EfficientNetV2, and Xception explore alternative architecture and scaling choices~\cite{tan_efficientnet_2020,tan2021efficientnetv2,chollet2017xception}. Pruning and quantization~\cite{liang2021pruning} and knowledge distillation~\cite{gou2021knowledge} reduce deployment cost. Surveys of TinyML also discuss architecture search and other methods for fitting learning workloads to constrained devices~\cite{capogrosso2024machine}. Hardware/algorithm co-design for edge processors~\cite{lee2020hardware} and adaptive inference under memory constraints~\cite{li2024flexnn} address additional platform restrictions.

YOLO and Dist-YOLO provide object-detection and distance-estimation examples~\cite{jocher2023ultralytics,vajgl2022dist-yolo}, while KITTI supplies a widely used driving-perception benchmark~\cite{noauthor_kitti_nodate}. F1Tenth provides a complementary environment for evaluating perception within a closed control loop~\cite{okelly2019f1tenth}. Jetson Nano and RTX-class GPU specifications~\cite{nvidia2019nvidia,nvidia2025nvidia}, together with discussions of 5G performance~\cite{ericsson20225g}, motivate heterogeneous edge/server deployment scenarios.

Such artifacts help identify candidate models and platforms. The paper's analysis then asks how their combined accuracy and latency affect control. An accuracy--latency tradeoff measured on a perception benchmark is a useful starting point for this comparison, but the preferred operating point depends on the plant, its controller, and the age of the information at actuation. The same candidate network can consequently have different value in different feedback loops. This observation connects efficient model design to the controller-selection and estimate-fusion questions in \cref{sec:eccontroller} without assuming that the largest feasible model is always the best choice.

\paragraph{Split computing and collaborative inference.}
Split computing distributes a network's layers across devices, and early exiting allows an intermediate prediction to avoid further computation. Surveys organize these complementary techniques~\cite{matsubara2022split}. Neurosurgeon demonstrated collaborative edge/cloud inference~\cite{kang2017neurosurgeon}, while CoEdge adaptively partitions inference workloads over heterogeneous edge devices~\cite{zeng2021coedge}. Communication cost can be reduced through quantization~\cite{li2018auto-tuning}, feature compression~\cite{choi2018deep}, compact feature coding~\cite{carra2023dnn}, and distilled or bottleneck representations~\cite{matsubara2019distilled,matsubara2022bottlefit}. CDE combines cutting, distillation, and encoding~\cite{sbai2021cut}. I-SPLIT uses interpretability to support splitting~\cite{cunico2022i-split}. Split-Et-Impera provides a distributed-application design framework~\cite{capogrosso2023split-et-impera}. Further extensions use predefined sparsity~\cite{capogrosso2024enhancing}, support multiple tasks~\cite{capogrosso2024mtl-split}, enable local-only split execution~\cite{capogrosso2025lo-sc}, or account for network congestion in multi-split computing~\cite{kim2025congestion-robust}.

These approaches can supply efficient perception implementations, but the controller must still interpret the estimates they produce. The hybrid architecture studied in this paper uses independent edge and cloud models, whose outputs differ in accuracy and arrival time. The controller designs of~\cite{ganguli2025trading,zhu2025controllers} address this distinction directly. With separate models, the edge can continue producing estimates while a cloud result is in transit, so receiving that result raises a question of combining information with different timestamps and error characteristics. Splitting one network instead primarily raises questions about partition placement and intermediate-feature communication. Both architectures can be useful, but they expose different choices to the controller. \Cref{sec:eccontroller} presents hybrid control designs alongside estimate-level fusion, so the deployment choice is evaluated through its effect on the controlled trajectory as well as its computation and communication costs.

\paragraph{Distributed learning and cloud resource management.}
Cloud-machine-learning surveys~\cite{soni2022machine,chan2023deep}
place collaborative inference within a wider systems context. Data-center energy efficiency~\cite{katal2022energy}, stable multi-cloud stream processing~\cite{nguyen2023storm-rts}, resource provisioning and workload scheduling~\cite{wang2024invar}, and learning-based computation offloading and service caching~\cite{wang2022a3c-based} address infrastructure-level objectives. Training introduces separate communication and computation costs, addressed by asynchronous split learning~\cite{chen2021communication} and resource-efficient federated learning and model personalization~\cite{zhang2024towards}.

These works concern how learning workloads are trained or served. The controller must also decide whether the expected improvement in tracking justifies using those resources. A training step can improve a model for many future observations. The benefit of processing a particular observation can diminish while the plant moves. Cloud infrastructure management and control-aware invocation therefore address complementary decisions. The former determines the service available to an accepted request. The latter determines which requests the physical system should generate.

\paragraph{When should a robot use remote inference?}
Cloud robotics allows robots to share data, models and computing resources~\cite{kehoe2015cloud}. For a moving robot, two scheduling decisions arise. Should the robot request help with the present observation? If it does, where should the request be served? The first decision is sequential. Spending part of a limited communication budget now leaves fewer opportunities to resolve future uncertainty. A learned offloading policy can weigh the expected improvement in perception against the cost of making a request~\cite{chinchali2019offloading}. The second decision depends on the load at each server. For example, RILaaS adapts the distribution of inference requests between edge and cloud resources as the load changes~\cite{tanwani2020rilaas}.

On a curved track, the local network might be uncertain about a distant object that has little influence on the next steering command. A much smaller error in the estimated road heading could change the command appreciably. Selecting a sequence of perception models to balance control cost against perception time makes this dependence explicit and accounts for the effect of error variance over several control steps~\cite{ghosh2022dynamicselection}. In \cref{ssec:sensitivity}, we examine how each error propagates through feedback. The scheduler in \cref{ssec:rl} must also account for how long the controller has been using an earlier estimate.

When several robots share a server, a request from one robot can delay a reply to another. In a mobile swarm, learned offloading policies can account for both changes in connectivity as robots move and competition for service~\cite{wang2021mobility}. For a fleet of vehicles, simultaneous requests can create a queue that invalidates the delay assumed when evaluating each controller in isolation. This connects the single-vehicle policies of \cref{sec:calling} to the shared-resource problem in \cref{sec:conclusion}.

\paragraph{Which parts of a measurement are worth transmitting?}
Even with a fixed request schedule, the amount of data sent can vary. An information bottleneck provides a way to ask which features of an observation are needed for estimation and control when communication is limited~\cite{pacelli2019taskdriven}. In robotic perception, a representation can be trained to preserve the output of a downstream task model, allowing the encoder to discard image detail that contributes little to the task~\cite{nakanoya2021codesign}. When several sensors provide correlated observations, separate encoders and a joint decoder can exploit this correlation and adapt the allocation of bandwidth as the available rate changes~\cite{li2023dynamicbandwidth}.

For video segmentation, the sensitivity of the network to different image regions can guide compression, while information shared across frames can reduce the number of frames transmitted~\cite{xiao2022stac}. Two distinct notions of sensitivity matter when a controller uses the resulting images. A change in the pixels can alter the perception output. A change in the estimated state can in turn affect the future motion of the plant, as discussed in \cref{ssec:sensitivity}. Compression can also shorten transmission time. Two policies with the same cloud call rate may therefore differ in the number of bytes transmitted, the age of the estimates and the resulting tracking error.

\paragraph{Measuring the accuracy and delay seen by the controller.}
The parameters of a controller model should reflect the deployed inference path. The nn-Meter predictor estimates inference latency by modeling the kernels that run on an edge device~\cite{zhang2021nnmeter}. ML-EXray compares intermediate outputs during development and deployment to identify sources of error~\cite{qiu2022mlexray}. For instance, a change in image preprocessing can alter the input to an otherwise unchanged network. A fusion rule calibrated on offline predictions may then give the deployed estimate too much weight. Nazar monitors deployed models across mobile devices and adapts them to common causes of drift~\cite{hao2025nazar}. Such changes warrant rechecking the bias and covariance estimates used in \cref{ssec:blue}.

Profiling sensing, inference and communication with PEERNet helps distinguish slow computation from a slow return path~\cite{narayanan2024peernet}. Either can shift the arrival of a result across a sampling boundary. Even if the number of complete periods of delay stays the same, the cloud result can switch from arriving just before to just after the edge result. The models in \cref{ssec:hybrid-control} show why this change affects the command applied to the plant.

\paragraph{Using delayed information and checking safety.}
The way a controller uses delayed information depends on what the remote model returns. In CloudEdgeVLA, a local policy learns to combine current images with features computed earlier by a remote vision--language model~\cite{peng2026cloudedgevla}. In \cref{ssec:blue}, the remote output is a state estimate with a known physical interpretation. The controller can therefore use a plant model and the intervening inputs to predict the current state and quantify the uncertainty introduced by that prediction.

On a networked F1Tenth vehicle, probabilistic verification can use a delayed observation and a model of network latency to restrict the available actions. The resulting runtime shield admits actions that satisfy a temporal-logic requirement with a specified probability~\cite{narasimhan2024safe}. The analysis in \cref{ssec:deviation} fixes the controller and its response to a missed deadline, then bounds the deviation over admissible timing sequences. The shield helps decide which actions the vehicle may take now. The deviation bound helps assess whether a proposed timing constraint leaves adequate physical clearance.

\paragraph{Selective invocation, information age, and learned scheduling.}
Event-triggered and self-triggered control reduce communication or actuation by adapting update times to system conditions~\cite{heemels2012introduction}. A related approach keeps local feedback periodic and automates the decision to invoke a cloud DNN according to the needs of the physical system~\cite{baykal2026cloud}. The age of the information matters because an estimate can lose value while the plant moves~\cite{xu2022aoi-centric}. Reinforcement learning offers a way to evaluate scheduling decisions through their subsequent effects~\cite{bo2021developing,sudvarg2025integrated}. In \cref{ssec:rl}, a query can influence tracking only after the reply arrives and a command based on that reply takes effect. The sensitivity prior guides early exploration while the agent learns this delayed relationship.

One can see the difference between the policies by considering a lost reply. A periodic scheduler simply waits for the next scheduled request. A scheduler monitoring the age of a measurement can detect that the expected refresh has yet to occur. Even with a rule that forces a new request, a bound on the age of the information also requires a bound on its delivery time. Connecting adaptive invocation to the admissible timing and uncertainty models used in formal analysis remains an open problem discussed in \cref{sec:conclusion}.

\paragraph{Environment-aware safety and digital twins.}
The acceptable deviation of a physical system depends on its environment as well as its internal dynamics. SOTERIA uses a formal digital-twin framework for latency-aware CPS safety assurance~\cite{wilson2025soteria}. Related physics-aware verification and mixed-criticality scheduling incorporate physical behavior into implementation decisions~\cite{wilson2024physics-aware,wilson2025physics-informed}. In the safety-tube formulation, the environment determines which deviations are acceptable. Controller design, perception accuracy and cloud invocation determine how far the vehicle actually deviates. A given tracking error may be tolerable along an open path but unacceptable near an obstacle or boundary. Consequently, the broader problem is to connect environmental requirements, models of physical evolution, and implementation choices. A tighter bend, for example, can change both the allowable lateral error and the time available to correct it.

\subsection{Paper Organization} \label{ssec:org}

We first describe how information and control flow through the implementation. We then quantify how errors and delays affect the physical system and use that analysis to guide controller design and cloud invocation. This progression introduces the necessary concepts before examining the choices that depend on them.

\Cref{sec:sys} establishes a common model for readers approaching the problem from control, machine learning, or real-time systems. It introduces the physical plant, sampled feedback, the Logical Execution Time (LET) paradigm, and weakly-hard timing constraints, then describes ML-based state estimation and the edge--cloud architecture. These definitions explain where estimation errors and delays enter the loop and provide the quantities used in the subsequent analyses. The F1Tenth example gives the models a concrete interpretation in terms of vehicle motion, perception, and computing resources.

\Cref{sec:safety} uses this model to relate implementation imperfections to physical behavior. Maximum deviation from a nominal trajectory connects admissible deadline-hit and deadline-miss patterns to a geometric safety allowance. Reachable-set propagation shows how bounded estimation errors accumulate under feedback, while sensitivity analysis identifies which errors most strongly influence that accumulation. Together, these tools explain what should be measured when comparing designs and why different perception channels may deserve different computational budgets. They also distinguish bounds that hold over a modeled set of behaviors from performance measurements on individual executions.

\Cref{sec:eccontroller} then examines how to use the information supplied by a chosen edge--cloud deployment. It derives augmented models for sub-period cloud delay and for the two multi-period cases distinguished by the arrival order of edge and cloud results. These models support feedback design that accounts for the inputs actually available within each period. The BLUE-based alternative predicts a delayed cloud estimate forward and fuses it with the current edge estimate before control is computed. Studying the two approaches together clarifies where compensation for imperfect information can be placed and which timing or uncertainty assumptions each approach requires. A velocity-regulation experiment shows how the choice of input strategy affects trajectory error.

\Cref{sec:calling} asks when the controller should request another cloud estimate. Fixed-period policies establish a baseline, probabilistic policies adapt resource use with limited runtime information, and RL-based policies learn invocation decisions from their effects on tracking. The sensitivity-derived learning prior connects this final design layer to the physical analysis introduced earlier. Throughout the section, the controller continues operating locally while calls determine the availability and age of supplementary information. This interaction explains why query rate, controller behavior, and estimation quality must be evaluated together.

Finally, \cref{sec:conclusion} brings these connections together and identifies open problems, including shared cloud resources, changing uncertainty models, and safety analysis for adaptive invocation. The larger problem addressed by the paper is how to turn a collection of perception models and computing resources into an effective closed-loop system. These decisions remain coupled throughout the design process. Changing a DNN or calling policy changes the information seen by the controller and can require revisiting the physical analysis. Their combination therefore supports an iterative co-design process grounded in the behavior of the plant.

\section{Background: Machine Learning \& Cyber-Physical Systems} \label{sec:sys}

Consider the steering correction that a vehicle makes as it enters a bend. A sensor captures a scan, a perception algorithm estimates the vehicle's heading relative to the track, and a controller computes a steering command. The vehicle has moved by the time the steering actuator responds. To predict the effect of the correction, we need to know which state the estimate describes, when the command takes effect, and what the actuator did in the meantime. We develop the model in this order, starting with the motion between samples and then adding the computation and communication that separate sensing from actuation.

\subsection{Control System Models} \label{ssec:sspace}

\subsubsection{From continuous motion to sampled states.}
The \emph{plant} is the physical system being controlled. Its state \(x(t)\in\mathbb R^{n_x}\) contains the information needed to predict its subsequent motion given the future input \(u(t)\in\mathbb R^{n_u}\). For example, position alone does not determine where a vehicle will be one second later. Its velocity matters as well. A useful starting point is the continuous-time linear time-invariant (LTI) model~\cite{astrom2008feedback}
\begin{equation}
 \dot x(t)=A_c x(t)+B_c u(t).
 \label{eq:lti-ct}
\end{equation}
Here \(A_c\) describes the plant's unforced motion and \(B_c\) maps actuator inputs to rates of change of the state. For a nonlinear plant, these matrices can describe small deviations from an operating point. In that case the range over which the linearization is accurate is part of the model assumptions.

A digital controller samples at times \(t_k=kh\) with period \(h>0\). Write \(x[k]=x(t_k)\). Suppose the actuator holds \(u[k]\) constant from \(t_k\) to \(t_{k+1}\), a convention called a \emph{zero-order hold}. The solution of \eqref{eq:lti-ct} over this interval is the sum of the free response and the accumulated effect of the input,
\[
 x(t_k+h)=e^{A_ch}x(t_k)+\int_0^h e^{A_c(h-s)}B_c u[k]\,ds .
\]
An input applied early in the interval affects the state for longer than one applied near its end. This accounts for the factor \(e^{A_c(h-s)}\) in the integral and will matter when two commands arrive at different times in \cref{ssec:hybrid-control}. Since the held input is constant, a change of integration variable gives
\begin{equation}
 x[k+1]=Ax[k]+Bu[k],\qquad
 A=e^{A_ch},\qquad B=\int_0^h e^{A_c s}B_c\,ds .
 \label{eq:lti-dt}
\end{equation}
This is an exact sampled model under the stated hold assumption. It also applies when \(A_c\) is singular.

\subsubsection{A running example.}
Consider motion along a line with position \(p\), velocity \(v\), and commanded acceleration \(u\). Integrating \(\dot p=v\) and \(\dot v=u\) gives
\begin{equation}
 \begin{bmatrix}p[k+1]\\v[k+1]\end{bmatrix}
 =
 \underbrace{\begin{bmatrix}1&h\\0&1\end{bmatrix}}_{A}
 \begin{bmatrix}p[k]\\v[k]\end{bmatrix}
 +\underbrace{\begin{bmatrix}h^2/2\\h\end{bmatrix}}_{B}u[k].
 \label{eq:double-integrator}
\end{equation}
For \(h=0.1\,\mathrm{s}\), an acceleration error of \(1\,\mathrm{m/s^2}\) sustained for one period changes the next position by only \(5\,\mathrm{mm}\). It also changes the velocity by \(0.1\,\mathrm{m/s}\). Even if subsequent accelerations are identical in the two executions, this velocity difference continues to change their separation. Feedback can correct the difference, so we must include the controller when reasoning about the longer-term effect of an error.

\subsubsection{Feedback, regulation, and tracking.}
A state-feedback controller uses an estimate \(\hat x[k]\) to compute \(u[k]=K\hat x[k]\), with \(K\in\mathbb R^{n_u\times n_x}\). We include the feedback sign in \(K\). To track a dynamically feasible reference \(x_r[k+1]=Ax_r[k]+Bu_r[k]\), use \(u[k]=u_r[k]+K(\hat x[k]-x_r[k])\). Subtracting the reference dynamics gives the same regulation problem in the tracking error \(e[k]=x[k]-x_r[k]\). In particular, if \(\varepsilon[k]=\hat x[k]-x[k]\), then
\begin{equation}
 e[k+1]=\underbrace{(A+BK)}_{F}e[k]+BK\varepsilon[k].
 \label{eq:tracking-dynamics}
\end{equation}
The two terms have distinct roles. The matrix \(F\) propagates a deviation already present, while \(BK\) determines how a new estimation error enters the loop. With exact estimates, \(e[k]=F^k e[0]\) converges to zero for every initial error precisely when all eigenvalues of \(F\) lie strictly inside the unit circle. A stable loop may still exhibit a large transient excursion. \Cref{sec:safety} examines how large that excursion can be.

One common way to choose \(K\) is the linear quadratic regulator (LQR)~\cite{lewis_optimal_2012}. With exact state feedback, it minimizes the nominal cost
\begin{equation}
 J=\sum_{k=0}^{\infty}
 \bigl(e[k]^\top Qe[k]+\Delta u[k]^\top R\Delta u[k]\bigr),
 \quad \Delta u[k]=u[k]-u_r[k],\quad Q\succeq0,\quad R\succ0 .
 \label{eq:lqr-background}
\end{equation}
The designer uses \(Q\) to weight state errors and \(R\) to penalize actuator effort. For example, scaling position and speed by their respective acceptable errors makes the two penalties comparable. A quadratic penalty discourages large deviations, whereas a track boundary imposes a hard constraint on every position. The latter requires a separate check.

\subsubsection{When does the actuator see a command?}
Under the one-period Logical Execution Time (LET) convention~\cite{jacob2020time-triggered1}, a job reads its inputs at the start of a period and releases its output at the end. A job that finishes early waits until this boundary. All jobs that meet their deadlines therefore have the same visible timing, even if their execution times differ. For regulation, let \(b[k]\) be the command held during period \(k\). Then \(b[k+1]=K\hat x[k]\) for an on-time job. With perfect measurements, the augmented dynamics are
\begin{equation}
 \begin{bmatrix}x[k+1]\\b[k+1]\end{bmatrix}
 =\begin{bmatrix}A&B\\K&0\end{bmatrix}
  \begin{bmatrix}x[k]\\b[k]\end{bmatrix}.
 \label{eq:let-buffer}
\end{equation}
Thus \(u[k]=b[k]=K\hat x[k-1]\) after initialization. A gain designed for immediate actuation must be checked against this new matrix~\cite{goswami2011co-design}. The same idea of retaining information from earlier periods underlies the longer delay models of \cref{sec:eccontroller}. There we allow an actuator to switch commands within a period, so the time of each arrival matters.

\subsubsection{Several tasks on one processor.}
For a periodic control task \(\tau_i\), let \(T_i\) be the time between releases, \(C_i\) the worst-case execution time, and \(D_i\) the deadline measured from each release. On one unit-speed processor a necessary capacity condition for all jobs to meet their deadlines under worst-case demand is \(U=\sum_i C_i/T_i\leq1\). In the ideal model of independent preemptible tasks with \(D_i=T_i\), earliest-deadline-first scheduling also makes this condition sufficient. Blocking, contention for a shared accelerator, and shorter deadlines require additional analysis.

For example, two tasks requiring \(6\) and \(5\,\mathrm{ms}\) every \(10\,\mathrm{ms}\) demand \(11\,\mathrm{ms}\) of service in each \(10\,\mathrm{ms}\) interval. Increasing the second period to \(20\,\mathrm{ms}\) reduces \(U\) from \(1.10\) to \(0.85\). For the second plant the matrices \(A\) and \(B\) now describe twice as much elapsed time per step. Period boosting and compressing~\cite{xu2023safety-aware2} explore increases and decreases in task periods to obtain compatible schedules subject to physical safety requirements. Changing a period and dropping selected jobs on the original time grid lead to different sampled dynamics.

\Needspace{13\baselineskip}
\subsubsection{Weakly-hard constraints.}
\begin{wrapfigure}{r}{0.46\textwidth}
 \centering
 \includegraphics[width=\linewidth]{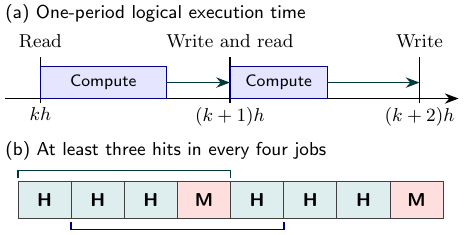}
 \caption{(a) A job reads at release and writes at the next boundary. (b) Every sliding window of four jobs contains at least three hits.}
 \label{fig:let-weaklyhard}
\end{wrapfigure}
A weakly-hard \((m,k)\) requirement allows some missed deadlines but restricts their distribution~\cite{bernat2001weakly}. At least \(m\) of every \(k\) consecutive jobs must meet their deadlines. The window slides by one job at a time. In \cref{fig:let-weaklyhard}(b), H denotes a hit and M a miss. The pattern HHHM\,HHHM satisfies \((3,4)\). In contrast, HHHM\,MHHH has the same overall hit count and three hits in each disjoint block of four, yet its middle window HMMH violates the constraint. The distinction matters because consecutive misses can leave the actuator holding the same command while the state continues to evolve.

The limiting case \(m=k\) requires every job to finish on time. With \(m=0\) the constraint imposes no restriction. A similar sliding window can describe cloud requests, but the event being counted must be specified. When a request is omitted the edge can still compute a fresh command. Even a guaranteed request every fourth period gives no bound on the return time without a bound on service and communication delays.
\finishwrap

\subsection{ML-based Perception Models} \label{ssec:mlperc}

\subsubsection{What the network estimates.}
Let \(s[k]\) denote a sensor observation acquired at \(kh\). For a camera, \(s[k]\) might contain millions of pixel intensities, although a controller may need only a few quantities such as distance and heading. A trained model \(f_\theta\) maps the observation to \(\hat x[k]=f_\theta(s[k])\). We use this notation when the network or a downstream estimator supplies the state needed for feedback. If the DNN estimates only some components, an observer or additional sensors must supply the rest. The sample index on \(\hat x[k]\) identifies the observation time even if the inference finishes much later.

\Needspace{15\baselineskip}
\subsubsection{Choosing a model for each platform.}
\begin{wrapfigure}{r}{0.47\textwidth}
 \centering
 \includegraphics[width=\linewidth]{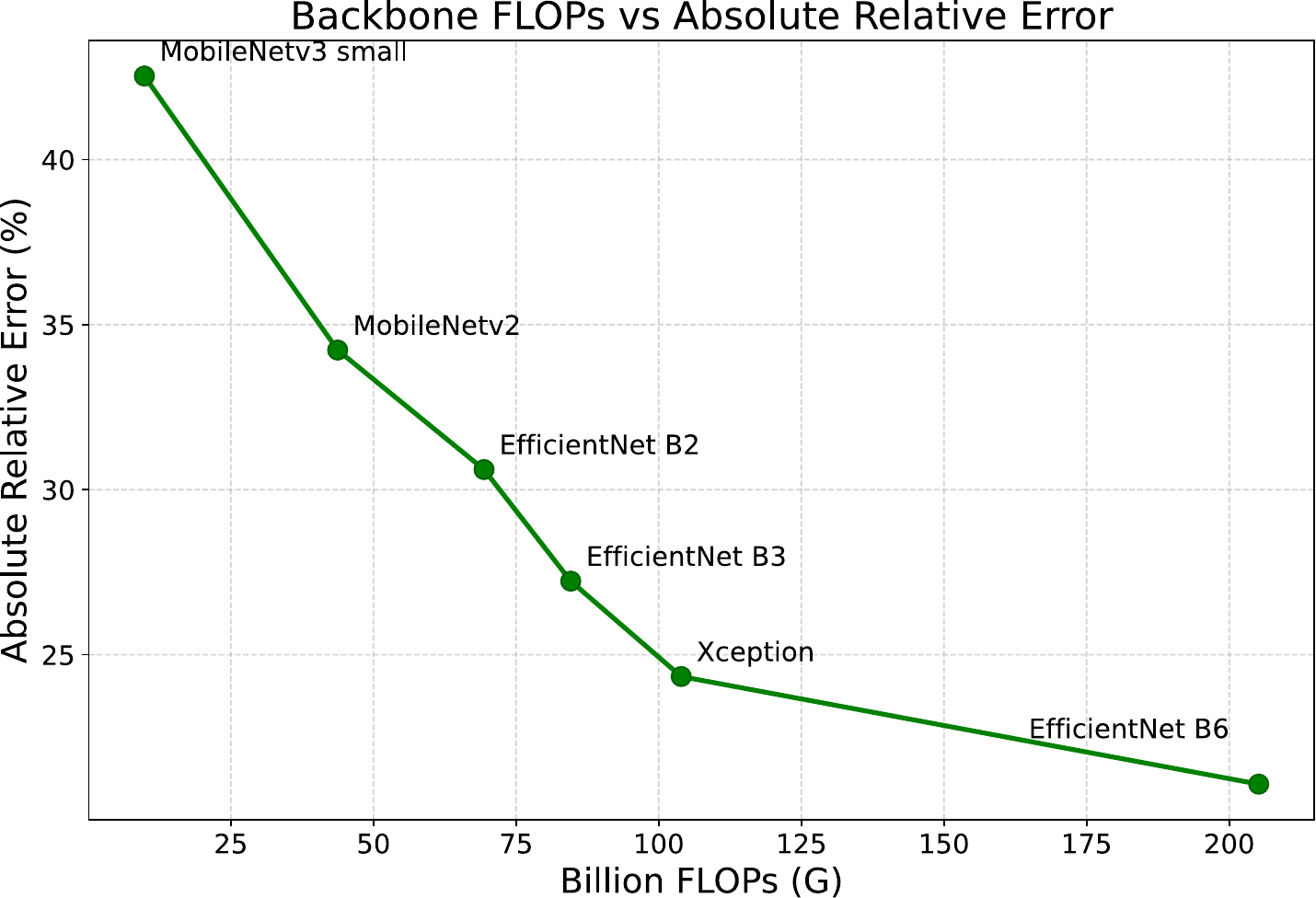}
 \caption{Distance estimation on KITTI with different Dist-YOLO backbones~\cite{xu2026building}. The horizontal axis measures computation in billions of floating-point operations per inference.}
 \label{fig:acc-lat-pareto}
\end{wrapfigure}
A small network can run locally on a robot with limited memory and computing power. A server can accommodate a larger network, but serving a request takes time and involves sending data over a network. MobileNets~\cite{ghoward2017mobilenets,howard2019searching} and the EfficientNet family~\cite{tan_efficientnet_2020,tan2021efficientnetv2} illustrate the architectural choices available to a designer.

\Cref{fig:acc-lat-pareto} compares feature extractors, or \emph{backbones}, for Dist-YOLO~\cite{vajgl2022dist-yolo} on KITTI~\cite{noauthor_kitti_nodate}. The entries for MobileNetV3-Small and EfficientNet-B6 require approximately \(9.83\) and \(205.17\) billion operations, respectively. The reported absolute relative errors are \(42.53\%\) and \(21.08\%\)~\cite{xu2026building}. Thus the larger backbone roughly halves that error at about twenty-one times the operation count. These measurements characterize image-based distance estimation. A LiDAR estimator for steering needs its own calibration.
\finishwrap

For positive ground-truth distances \(r_i\), the mean absolute relative error is \(N^{-1}\sum_{i=1}^{N}|\hat r_i-r_i|/r_i\). An error of one meter contributes \(20\%\) at five meters and \(5\%\) at twenty meters. Neither the individual signed errors nor their variation over time can be recovered from this average. Likewise, a count of floating-point operations alone cannot predict latency on a given processor. Memory transfers, parallelism and contention affect the time between sensor acquisition and availability of the estimate~\cite{zhang2021nnmeter,qiu2022mlexray,narayanan2024peernet}.

\subsubsection{Characterizing estimation error.}
For either channel write the estimate as the true state at acquisition plus an error. A simple statistical model for appropriately scaled coordinates is
\begin{equation}
 \hat x[k]=x[k]+\varepsilon[k],\qquad
 \varepsilon[k]\sim\mathcal N(0,\sigma^2 I).
 \label{eq:est-noise}
\end{equation}
In this illustrative model the errors have zero mean, with the same variance in each coordinate. Taking \(\sigma_C<\sigma_E\) expresses a cloud accuracy advantage at the \emph{same measurement time}. An estimate of distance in meters and one of heading in radians generally need different scales. More generally, write \(\mu_i=\mathbb E[\varepsilon_i]\) and \(P_i=\mathbb E[(\varepsilon_i-\mu_i)(\varepsilon_i-\mu_i)^\top]\) for \(i\in\{E,C\}\). The diagonal entries of \(P_i\) are variances, while its other entries describe how errors in different components vary together.

To estimate these quantities, pair each prediction in a calibration run with ground truth at the sensor time. For \(N>1\) residuals \(r_\ell=\hat x[\ell]-x[\ell]\), compute
\[
 \bar r=\frac{1}{N}\sum_{\ell=1}^{N}r_\ell,\qquad
 \widehat P=\frac{1}{N-1}\sum_{\ell=1}^{N}
       (r_\ell-\bar r)(r_\ell-\bar r)^\top .
\]
A persistent bias requires correction or explicit modeling. Paired residuals from the two pipelines also reveal whether their errors tend to have the same sign, a consideration in \cref{ssec:blue}. Two networks processing the same partially occluded scene can make similar mistakes.

The choice of uncertainty model depends on the question. For linear unbiased fusion we need means and covariances. To cover every error in a specified range in \cref{ssec:reachable}, we impose a bounded set such as \(|\varepsilon_i[k]|\leq\delta_i\) for each state component \(i\). A Gaussian distribution with positive variance assigns some probability to errors outside any finite interval. Consequently, a multiple of an empirical standard deviation cannot by itself justify a deterministic bound on all future errors.

\Needspace{18\baselineskip}
\subsection{Edge-Cloud Hybrid Systems} \label{ssec:ecsystem}

\subsubsection{Two paths from a measurement to a command.}
\begin{wrapfigure}[19]{r}{0.49\textwidth}
 \centering
 \includegraphics[width=\linewidth]{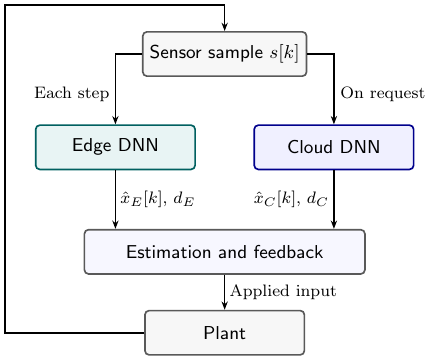}
 \caption{The local path processes each sample. A request also sends a sample to the cloud. The controller uses the available estimates and their time stamps.}
 \label{fig:ec-arch}
\end{wrapfigure}
In \cref{fig:ec-arch} the local DNN processes \(s[k]\) and produces \(\hat x_E[k]\) after a delay \(d_E\). If the scheduler sends a request, a separate model processes that observation on the server and returns \(\hat x_C[k]\) after a delay \(d_C\). Each path can produce a complete estimate. This is what allows the local loop to operate while the remote path is busy.

A useful way to profile the cloud path is to record when the input leaves the vehicle, when the server starts and finishes processing it, and when the reply becomes usable. The end-to-end delay includes the uplink, queueing, computation and downlink. If the server processes a batch of requests together, for example, the first request in the batch must wait for the others to arrive. A high peak data rate on a wireless link gives little information about queueing at the server. Moreover, transmission times in the two directions can differ appreciably~\cite{ericsson20225g,narayanan2024peernet}.
\finishwrap

\subsubsection{Interpreting the delay in control periods.}
Write the aggregate delay as
\begin{equation}
 d_C=d_{\rm up}+d_{\rm queue}+d_{\rm inf}+d_{\rm down}
     =nh+\delta,\qquad n=\lfloor d_C/h\rfloor,\quad 0\leq\delta<h .
 \label{eq:cloud-delay}
\end{equation}
Here the transmission terms include the associated data handling. Suppose for now that we submit every sample, that the delay is constant and that the pipeline can sustain this rate. In period \(k\), the reply for sample \(k-n\) arrives at \(kh+\delta\). If \(\delta>0\), this reply is still in transit at the start of the period. When both pipelines have filled, the last reply then available is for sample \(k-n-1\).

For example, let \(h=100\,\mathrm{ms}\), \(d_E=20\,\mathrm{ms}\) and \(d_C=235\,\mathrm{ms}\). A measurement acquired at time zero produces a local estimate at \(20\,\mathrm{ms}\) and a cloud estimate at \(235\,\mathrm{ms}\). In period \(2\), the edge result for the \(200\,\mathrm{ms}\) sample arrives at \(220\,\mathrm{ms}\), fifteen milliseconds before the cloud result for time zero. Reducing \(d_C\) to \(210\,\mathrm{ms}\) reverses the arrival order even though \(n=2\) in both cases. These are the two multi-period cases in \cref{ssec:hybrid-control}. For \(d_E\leq d_C<h\) both estimates concern the current sample. The sub-period case still requires a decision about which command to apply while waiting.

\subsubsection{Delay, age, and usefulness.}
Delay describes a particular request. At a decision time \(t\), the \emph{age} of the information in use is \(t-t_s\), where \(t_s\) is the time stamp of the underlying sample. Age continues to increase between replies. In particular, even a network with a constant delay can deliver information of widely varying age at successive control decisions if the scheduler skips requests.

To see why the distinction matters, consider using a cloud estimate of \(x[k-n]\) directly as an estimate of \(x[k]\). Its error at the new time is
\begin{equation}
 \hat x_C[k-n]-x[k]=\varepsilon_C[k-n]
                     +\bigl(x[k-n]-x[k]\bigr).
 \label{eq:staleness}
\end{equation}
The first term is a perception error. The second is the motion since acquisition, which persists even for perfect remote perception. At a constant \(2\,\mathrm{m/s}\), a vehicle moves \(0.4\,\mathrm{m}\) in \(200\,\mathrm{ms}\). A predictor can use the known speed and applied inputs to account for this motion. Its own error then depends on how accurately those dynamics are modeled. This is the starting point for \cref{ssec:blue}.

\subsubsection{The F1Tenth examples.}
The F1Tenth platform~\cite{okelly2019f1tenth} provides a vehicle-scale setting for these questions. A typical edge--cloud setup pairs an onboard processor such as a Jetson Nano with a workstation GPU~\cite{nvidia2019nvidia,nvidia2025nvidia}. The vehicle examples in this paper address different tasks. The comparison in \cref{ssec:ecresults} studies bringing a simulated vehicle to rest. The lane-following examples in \cref{sec:calling} concern how closely a vehicle follows a path. The sampling periods, error measures and delay settings belong to the respective experiments.

\begin{figure}[htbp]
 \centering
 \includegraphics[width=0.85\linewidth]{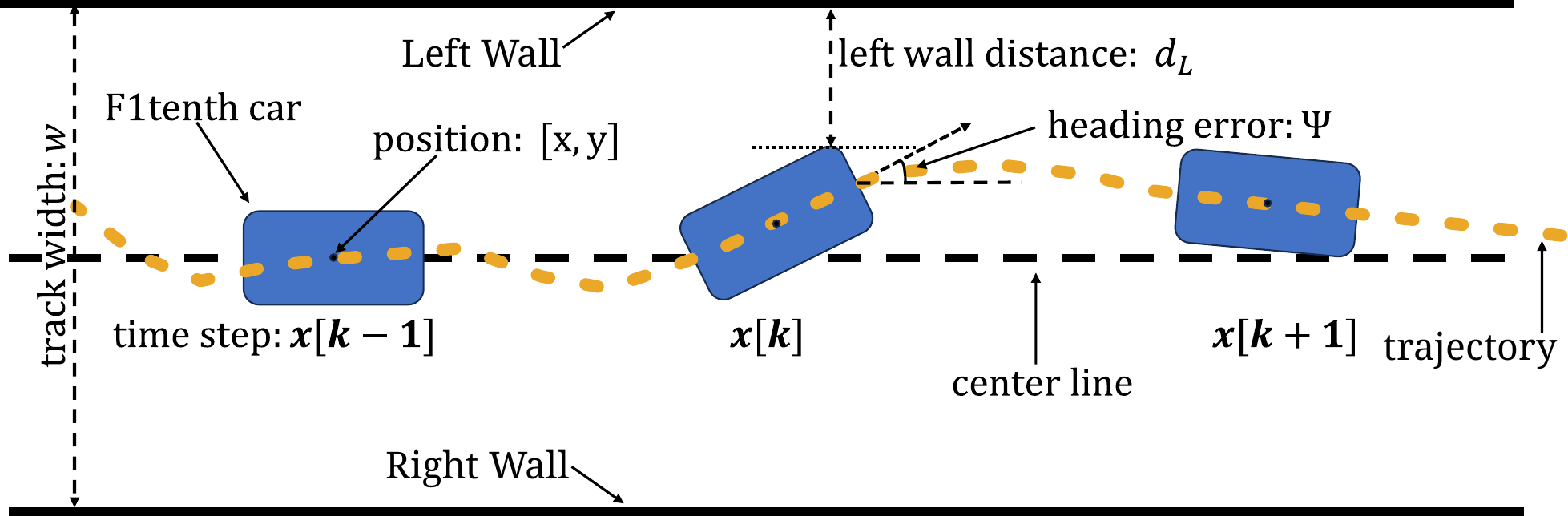}
 \caption{Track geometry for F1Tenth lane following. The lateral position and heading change between consecutive samples. The dashed centerline gives the reference path.}
 \label{fig:f1tenth}
\end{figure}

In the straight segment of \cref{fig:f1tenth}, let \(w\) be the track width and \(d_L\) the perpendicular distance from the vehicle center to the left wall. A signed cross-track error is \(e_y=d_L-w/2\), positive toward the right. A controller also needs the heading relative to the centerline, since a vehicle on the centerline but pointing away from it will soon drift. At speed \(v\) and small heading error \(\psi\) measured toward the right in radians, \(\dot e_y=v\sin\psi\approx v\psi\). Thus an error in heading influences future lateral position. This example motivates two questions for \cref{sec:safety}. How much clearance does the vehicle have, and how much of it could the combined effects of estimation and timing errors consume?

\Needspace{9\baselineskip}
\section{Notions of System-Level Safety} \label{sec:safety}

Suppose that two controllers return a vehicle to the center of a lane after a disturbance.
One does so smoothly, while the other briefly steers the vehicle across the lane boundary.
Both responses may be stable, and their average tracking errors over a long drive may be quite similar.
The safety requirement, however, concerns what happens \emph{during} the recovery.
How far can the vehicle move from the centerline, and can it do so under a pattern of computation delays that the platform permits?

We consider two ways of answering such questions over a horizon of \(H\) sampling intervals.
In \cref{ssec:deviation}, we fix a reference path and study how far the implementation can depart from it when some control jobs miss their deadlines.
In \cref{ssec:reachable}, we allow a range of initial states and perception errors and ask which states the plant can reach.
The spread of these states gives a way to compare perception designs.
\Cref{ssec:sensitivity} then asks how much of that spread can be traced to errors in a particular estimate.
The distinction matters when the same computational budget can improve either a vehicle's heading estimate or its estimate of distance to a wall.

\subsection{Deviations from Nominal Behavior} \label{ssec:deviation}

\subsubsection{Choosing a reference.}

Let \(\tau_{\mathrm{nom}}=(x_{\mathrm{nom}}[0],\ldots,x_{\mathrm{nom}}[H])\) be the nominal trajectory for a specified initial state and reference command.
For example, we can simulate a controller that receives exact state measurements and completes every job on time.
To isolate the effect of deadline misses, we retain the same sampling period and the same nominal sensing-to-actuation delay in both runs.
If instead we compare a deployed system with an ideal controller having no delay, the measured deviation includes the effect of that delay as well.

The application determines which part of the state we should compare.
Write \(y[k]=P x[k]\) for the output of interest and \(y_{\mathrm{nom}}[k]=P x_{\mathrm{nom}}[k]\) for its nominal value.
For a vehicle model containing planar position, heading and speed, \(P\) can select the two position coordinates.
For speed regulation, it selects speed.
This choice keeps the distance physically meaningful and avoids adding squared errors in meters, radians and meters per second without an explicit scaling.
The reference can also be supplied directly, as when a map specifies the centerline of a racetrack.

\subsubsection{Distance to a path and error at a given time.}

For a lane-following task, the \emph{cross-track error} (CTE) is the distance from the vehicle's position to the reference path.
With a sampled reference, the largest such distance along an actual trajectory \(\tau\) is
\begin{equation}
  d(\tau,\tau_{\mathrm{nom}})
    = \max_{0\leq k\leq H} d_{\mathrm{CTE}}[k],
  \qquad
  d_{\mathrm{CTE}}[k]
    = \min_{0\leq j\leq H} \|y[k]-y_{\mathrm{nom}}[j]\|_2 .
  \label{eq:max-dev}
\end{equation}
The inner minimum finds the nearest reference sample.
The outer maximum selects the instant at which the vehicle is farthest from the sampled path.
For a continuous centerline one minimizes over all points on that curve.
Using only samples can overestimate the distance to the curve, particularly when the samples are widely spaced.
For a piecewise-linear centerline the inner minimization can instead use the distance to each line segment.

For example, suppose consecutive reference samples on a straight road have coordinates \((0,0)\) and \((2,0)\) in meters. At \((1,0.1)\) the vehicle is only \(0.1\,\mathrm{m}\) from the centerline, yet it is \(\sqrt{1^2+0.1^2}\,\mathrm{m}\) from either sample. A distance of just over a meter in this calculation largely reflects the spacing of the waypoints. Projecting onto the segment between them recovers the lateral error.

The distance in \eqref{eq:max-dev} is directed.
It checks whether every visited position is close to the path.
A stationary vehicle at the start of the path could pass this test while making no progress.
An application with arrival-time requirements must therefore also check progress or tracking at prescribed times.
In particular, choosing \(j=k\) as one candidate in each minimum gives
\begin{equation}
  d(\tau,\tau_{\mathrm{nom}})
  \leq d_{\mathrm{time}}(\tau,\tau_{\mathrm{nom}})
  :=\max_{0\leq k\leq H}\|y[k]-y_{\mathrm{nom}}[k]\|_2 .
  \label{eq:aligned-deviation}
\end{equation}

\Needspace{15\baselineskip}
\begin{wrapfigure}{r}{0.48\textwidth}
  \centering
  \includegraphics[width=\linewidth]{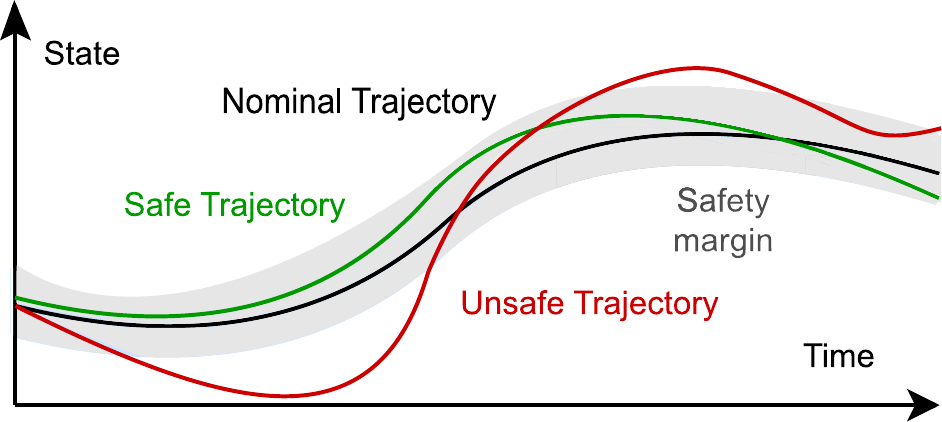}
  \caption{A time-dependent safety tube about a nominal response. The green trajectory stays within the allowed band, while the red one leaves it.}
  \label{fig:safety-tube}
\end{wrapfigure}
The time-aligned comparison in \cref{fig:safety-tube} tests the measured output against the nominal one at the same instant.
A vehicle following the centerline a few meters behind schedule may have a large time-aligned position error and almost no cross-track error.
Thus, a bound on \(d_{\mathrm{time}}\) also bounds \(d\), but a failure of the time-aligned test alone need not imply departure from the lane.
This observation lets us use a time-indexed reachability calculation~\cite{hobbs2022safety} to obtain a conservative bound for a geometric tracking requirement.

To choose an allowable deviation \(d_{\mathrm{safe}}\), consider a straight track of width \(w\) and a vehicle of width \(w_{\mathrm{car}}\) aligned with the track.
Its center can move laterally by \((w-w_{\mathrm{car}})/2\) before the vehicle touches a wall.
Subtracting a positive clearance from this value leaves room for a safety margin.
\finishwrap
On a curved track or with a rotated vehicle, the footprint, orientation, and local geometry determine the appropriate clearance.
The condition \(d\leq d_{\mathrm{safe}}\) establishes the desired spatial requirement at the sampling instants if the entire corresponding tube fits inside the admissible region.
A guarantee between samples additionally requires bounding the continuous motion within each interval.

\subsubsection{What happens when a deadline is missed?}

A deadline miss specifies that a new command is unavailable when expected.
To predict the motion that follows, we also need to know what the actuator applies and what happens to the unfinished job.
Under the Logical Execution Time convention in \cref{ssec:sspace}, let \(u[k]\) be the input applied throughout interval \(k\).
For a simple feedback law with exact sensing, a job released at its start computes \(Kx[k]\) for the next interval.
Writing \(z[k]=(x[k]^\top,b[k]^\top)^\top\) with \(b[k]=u[k]\) as in \eqref{eq:let-buffer}, we can express a hit and two possible responses to a miss using the matrices~\cite{hobbs2022safety}
\begin{equation}
  z[k+1]=M_a z[k],\qquad
  M_{\mathrm{hit}}=\begin{bmatrix}A&B\\K&0\end{bmatrix},\quad
  M_{\mathrm{hold}}=\begin{bmatrix}A&B\\0&I\end{bmatrix},\quad
  M_{\mathrm{zero}}=\begin{bmatrix}A&B\\0&0\end{bmatrix}.
  \label{eq:miss-matrices}
\end{equation}
All three matrices have the same first block row because the plant has already evolved under \(u[k]\) when the deadline is reached.
Their second rows determine what happens next.
Under \emph{Hold-and-Kill}, the actuator retains \(u[k]\) and the unfinished job is discarded.
Under \emph{Zero-and-Kill}, that job is also discarded, but the actuator applies zero.
Holding a steering command can help while the vehicle is following a constant-radius bend and can prolong a turn when it should be straightening out.
The better choice depends on the motion and the controller.

Under \emph{Skip-Next}, the late job continues, and new releases are skipped while it remains active.
The actuator can either hold its input or apply zero in the meantime.
When the job finishes, its result refers to the state sampled at the original release.
The model must therefore remember this sample or the pending command and whether a job is still in progress.
A skipped invocation of cloud perception in \cref{sec:calling} has a different effect.
The local controller can still compute and apply a new command in that interval.

\subsubsection{From timing patterns to a deviation bound.}

For a fixed miss response, a word \(a_0\cdots a_{H-1}\) of hits and misses determines a sequence of updates.
For the two kill strategies the final augmented state is \(M_{a_{H-1}}\cdots M_{a_0}z[0]\), where each miss selects the appropriate matrix in \eqref{eq:miss-matrices}.
Changing the order of a hit and a miss can change this product.
Furthermore, two sequences leading to the same final state can have quite different intermediate deviations.
We therefore check the entire evolution for every admissible pattern.

A finite automaton can specify which words to consider.
For a weakly-hard \((m,k)\) constraint, encode a hit by \(1\) and a miss by \(0\).
One construction stores the ordered suffix of up to \(k-1\) outcomes.
Upon appending an outcome, it rejects a completed window containing fewer than \(m\) hits and otherwise keeps the newest \(k-1\) symbols.
The order matters.
Under \((3,4)\), the histories \(011\) and \(110\) both permit another hit.
The new suffixes are \(111\) and \(101\), respectively, so only the former permits a miss immediately afterward.
A count alone would lose this distinction.

One can initialize the automaton with a specified preceding history or consider all admissible starting histories.
For a fresh run with no history, the window test first applies once \(k\) symbols are available.
The straightforward suffix construction can require exponentially many states in \(k\), although particular constraints admit smaller representations.
A scheduler satisfying the constraint may realize only a subset of these words.
Including additional words is conservative for a worst-case bound.

\subsubsection{The bounded runs method.}

A direct traversal can share the computation of identical prefixes, but the number of distinct words can still grow exponentially with \(H\).
The bounded runs method limits this enumeration to blocks of at most \(r\) steps~\cite{hobbs2022safety}.
Within a block, it propagates the augmented state along allowed transitions.
At a block boundary it collects the sets reaching each automaton location in an enclosing set, such as a bounding box.
Keeping separate enclosures for different locations preserves the timing information needed to decide which transitions may follow.

\begin{algorithm}[htbp]
  \DontPrintSemicolon
  \SetAlgoLined
  \KwIn{Timing automaton with transition maps, initial sets \(Z_q\) at locations \(q\), output map \(P_z z=Px\), nominal outputs, horizon \(H\), block length \(r\geq 1\)}
  \KwOut{Upper bound \(\bar d\) on time-aligned deviation from the nominal outputs}
  \(t\leftarrow 0\), \(\bar d\leftarrow\max_{q,\,z\in Z_q}\|P_z z-y_{\mathrm{nom}}[0]\|_2\)\;
  \While{\(t<H\)}{
    \(b\leftarrow\min(r,H-t)\)\;
    Starting with the nonempty \(Z_q\), traverse all allowed prefixes of length at most \(b\), propagating the sets along each prefix\;
    \For{\(s=1,\ldots,b\)}{
      For each location \(q\), enclose the union of sets reaching \(q\) after \(s\) steps in \(Y_q(s)\), retaining empty sets where no prefix reaches \(q\)\;
      \(\bar d\leftarrow\max\bigl\{\bar d,\ \max_{q,\,z\in Y_q(s)}
                       \|P_z z-y_{\mathrm{nom}}[t+s]\|_2\bigr\}\)\;
    }
    \(Z_q\leftarrow Y_q(b)\) for each \(q\), \(\quad t\leftarrow t+b\)\;
  }
  \Return{\(\bar d\)}\;
  \caption{A block formulation of \textsc{BoundedRuns}~\cite{hobbs2022safety} for a fixed nominal output sequence.}
  \label{alg:boundedruns}
\end{algorithm}

Algorithm~\ref{alg:boundedruns} illustrates this calculation for a fixed nominal sequence, assuming at least one run reaches the horizon.
At the start of a block, each true augmented state belongs to its location's enclosure.
Propagating that enclosure through an allowed transition includes the true successor.
Taking an enclosing set of the resulting union preserves this inclusion, so induction over the blocks gives \(d\leq d_{\mathrm{time}}\leq\bar d\).
The maxima over the sets can also be replaced by certified upper bounds.
For example, a box enclosing the output errors gives a bound by taking the Euclidean norm of the largest absolute coordinate values.

A longer block delays the loss of information due to enclosing unions and can improve the bound at increased computational cost.
If \(\bar d\leq d_{\mathrm{safe}}\), every modeled run passes the sampled deviation test over the specified horizon.
A larger bound may reflect conservatism in the enclosures or in \eqref{eq:aligned-deviation}.
One can then refine the analysis or look for an actual violating trajectory.

\subsubsection{Interpreting root-mean-square error.}

The maximum records the largest excursion.
To describe typical tracking quality within a run, let \(e_y[k]\) denote the tracking error at the \(k\)-th of \(N\) evaluated samples.
The root-mean-square error (RMSE) is
\begin{equation}
  \operatorname{RMSE}
  =\left(\frac{1}{N}\sum_{k=0}^{N-1}\|e_y[k]\|_2^2\right)^{1/2}.
  \label{eq:rmse}
\end{equation}
For \(e_y[k]=y[k]-y_{\mathrm{nom}}[k]\) this has the units of the output.
For instance, one lateral error of \(0.5\,\mathrm{m}\) and 99 zero errors give an RMSE of \(0.05\,\mathrm{m}\).
A safety allowance of \(0.2\,\mathrm{m}\) would still have been exceeded.

\Needspace{17\baselineskip}
\begin{wrapfigure}{r}{0.49\textwidth}
  \centering
  \includegraphics[width=\linewidth]{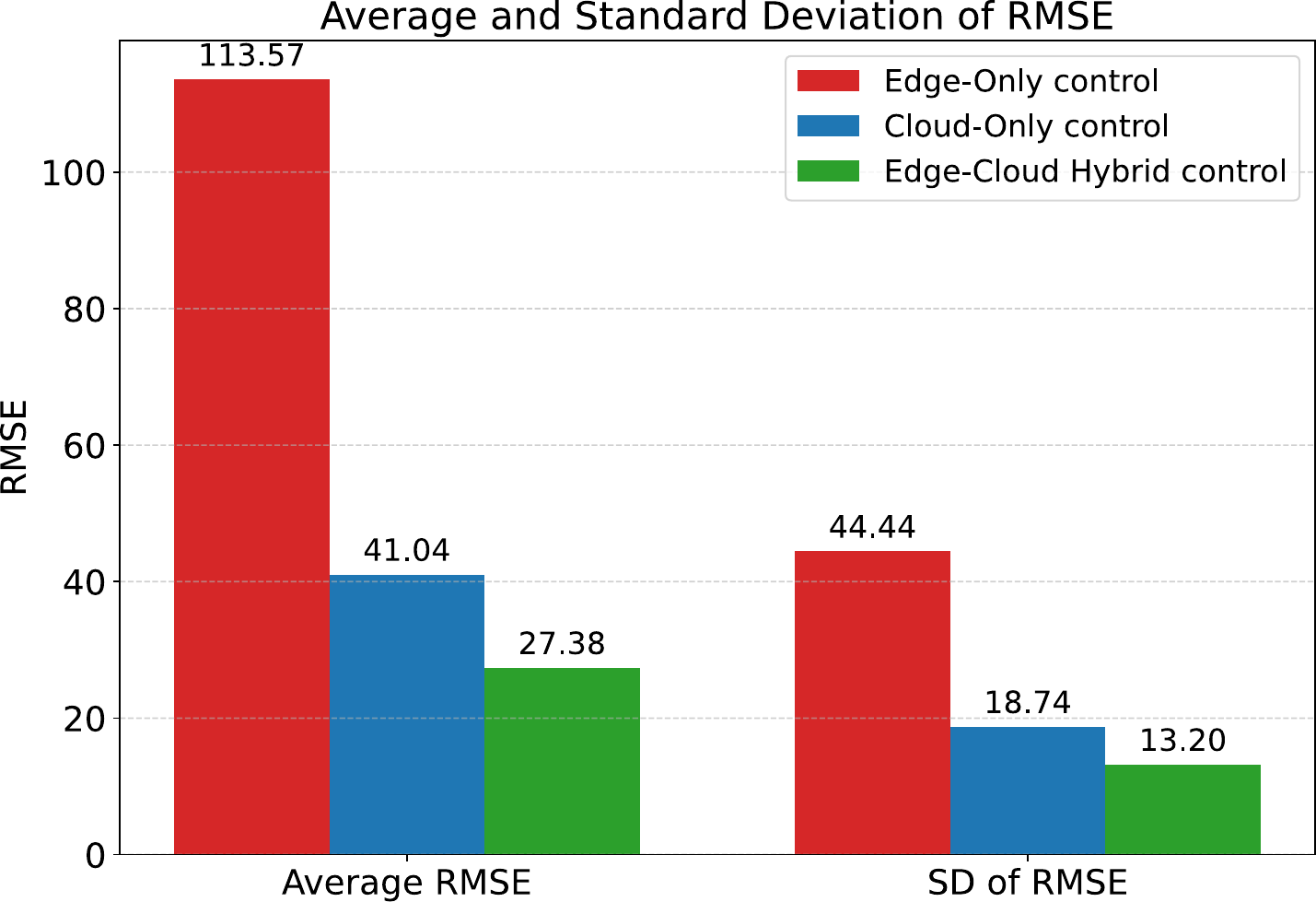}
  \caption{Mean and standard deviation of the reported RMSE across runs of the F1Tenth velocity-control simulation~\cite{ganguli2025trading,xu2026building}.}
  \label{fig:rmse-comparison}
\end{wrapfigure}
The definition of \(e_y[k]\) is important when interpreting experiments.
In the velocity-control example in \cref{ssec:ecresults}, the reported RMSE uses the relative error in the observable scalar state, \(e_y[k]=(y[k]-y_{\mathrm{nom}}[k])/y_{\mathrm{nom}}[k]\)~\cite{ganguli2025trading,xu2026building}.
This normalization requires nonzero nominal values and gives considerable weight to samples with small denominators.
An absolute error or a fixed physical scale is preferable when the reference passes through zero.

\Cref{fig:rmse-comparison} illustrates two levels of averaging.
Each simulation run yields one RMSE.
The first group of bars gives the mean of those values across runs and the second gives their standard deviation.
The hybrid controller's mean of \(27.38\) is about \(76\%\) below the edge-only mean of \(113.57\) and \(33\%\) below the cloud-only mean of \(41.04\).
These comparisons apply to the given simulation settings.
They do not establish a bound on the largest excursion over all admissible executions.
\finishwrap

\subsection{Size of the Reachable Set} \label{ssec:reachable}

Suppose now that every control update is available on time, but perception errors can occur at every step.
Even from the same initial state, different sequences of errors can lead to different positions.
The \emph{reachable set} \(\mathcal R_k\) collects all states possible at instant \(k\) under the assumed initial conditions and errors.
This formulation lets us ask whether all possible states satisfy a constraint and how much the choice of a perception model affects the answer.

\subsubsection{From estimation error to state uncertainty.}

For clarity, we specialize \eqref{eq:tracking-dynamics} to a zero reference and immediate feedback \(u[k]=K(x[k]+\varepsilon[k])\).
Substitution in \eqref{eq:lti-dt} gives
\begin{equation}
  x[k+1]=F x[k]+D\varepsilon[k],\qquad
  F=A+BK,\qquad D=BK .
  \label{eq:uncertain-feedback}
\end{equation}
The matrix \(D\) describes how a perception error changes the next state through the control input.
The matrix \(F\) describes how the resulting change persists or decays over subsequent steps.
For delayed feedback, the same reasoning applies to a suitably augmented system, as in \cref{sec:eccontroller}.

We now require a bound for each component of the error,
\begin{equation}
  \varepsilon[k]\in E
    =\{e\in\mathbb R^{n_x} \mid |e_i|\leq\delta_i,\ i=1,\ldots,n_x\},
    \qquad \delta_i\geq 0 .
  \label{eq:interval-E}
\end{equation}
The interval model makes a different assumption from the statistical description in \eqref{eq:est-noise}.
A Gaussian variable with positive variance can exceed any finite interval with positive probability.
An empirical error range or a multiple of a standard deviation therefore needs further justification before it can serve as a deterministic bound.
All set-based guarantees below are conditional on the specified error and initial-state sets.

Let \(X_0\) be the set of possible initial states.
For a matrix \(L\), write \(L X=\{Lx\mid x\in X\}\).
The Minkowski sum \(X\oplus Y=\{x+y\mid x\in X,\ y\in Y\}\) collects all pairwise sums.
Applying these operations to \eqref{eq:uncertain-feedback} yields
\begin{equation}
  \mathcal R_0=X_0,\qquad
  \mathcal R_{k+1}=F\mathcal R_k\oplus DE .
  \label{eq:reach-iter}
\end{equation}
This recursion is exact when every error in \(E\) is allowed at every step for every reachable state.
If errors depend on the state or on past errors, allowing all these combinations can give an outer approximation.
For the model that allows every error in \(E\) at every step, repeated substitution gives
\begin{equation}
  \mathcal R_k=F^k X_0\oplus
       \bigoplus_{j=0}^{k-1} F^{k-1-j} DE,\qquad k\geq 1 .
  \label{eq:reach-unrolled}
\end{equation}
The first term tracks the initial uncertainty.
Each subsequent term represents a new error entering at time \(j\) and propagating for \(k-1-j\) further steps.

\subsubsection{Computing with zonotopes.}

To represent these sets, a \emph{zonotope} uses a center \(c\) and a matrix \(G\) whose columns are called generators,
\begin{equation}
  \mathcal Z(c,G)=\{c+G\xi\mid \xi\in\mathbb R^p,\
                     \|\xi\|_\infty\leq 1\},\qquad G\in\mathbb R^{n_x\times p}.
  \label{eq:zonotope-def}
\end{equation}
Each generator is a direction vector that can be added to the center with a coefficient between \(-1\) and \(1\).
Two nonparallel generators in the plane sweep out a parallelogram.
The error box in \eqref{eq:interval-E} is \(\mathcal Z(0,G_E)\), where \(G_E=\operatorname{diag}(\delta_1,\ldots,\delta_{n_x})\).

A linear map acts on the center and each generator.
A Minkowski sum adds centers and concatenates the two lists of generators, since the coefficients in the two sets can be chosen separately~\cite{althoff2021set}.
Consequently, if \(\mathcal R_k=\mathcal Z(c_k,G_k)\), then
\begin{equation}
  c_{k+1}=Fc_k,\qquad
  G_{k+1}=\bigl[\,FG_k\ \ DG_E\,\bigr].
  \label{eq:reach-generators}
\end{equation}
The number of columns can grow by \(n_x\) per step.
For long horizons, replacing a group of generators by a box enclosing their contributions can limit this growth at the expense of precision.

\Needspace{16\baselineskip}
\begin{wrapfigure}{r}{0.53\textwidth}
  \centering
  \includegraphics[width=\linewidth]{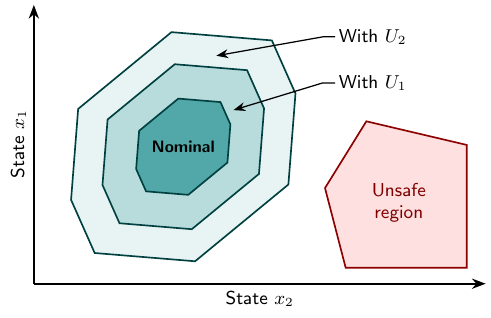}
  \caption{Schematic projections at one instant for nominal dynamics and two uncertainty sets \(U_1\) and \(U_2\). The red region is unsafe.}
  \label{fig:reachable-sets}
\end{wrapfigure}
\Cref{fig:reachable-sets} illustrates the effect of enlarging the allowed errors while keeping the dynamics fixed.
If \(U_1\subseteq U_2\), then every sequence allowed by \(U_1\) is also allowed by \(U_2\).
The resulting reachable sets are therefore nested at each fixed time.
Sets at successive instants need not be nested, since the plant moves and feedback may reduce the effect of earlier errors.

To establish safety for a region \(\mathcal X_{\mathrm{safe}}\), we check \(\mathcal R_k\subseteq\mathcal X_{\mathrm{safe}}\) for every \(0\leq k\leq H\).
If an outer approximation intersects the unsafe region, the test is inconclusive.
A state responsible for the intersection may have been introduced by the approximation.
Even an actual reachable violation demonstrates that \emph{some} admissible execution can violate the requirement, while others may remain safe.
\finishwrap

For a linear constraint \(a^\top x\leq b\), the inclusion test has a particularly simple form.
Over a zonotope each generator coefficient can take the sign that maximizes its contribution along \(a\).
Thus the condition at time \(k\) becomes
\begin{equation}
  \max_{x\in\mathcal R_k}a^\top x
      =a^\top c_k+\|G_k^\top a\|_1\leq b .
  \label{eq:reach-support}
\end{equation}
For example, a lateral position restricted to \([-b,b]\) gives two tests, one for each sign of the lateral coordinate.
Testing each face in this way also handles a safe region specified by several linear inequalities.

\subsubsection{Measuring spread and allocating computation.}

For a nonempty compact set \(\mathcal R\), its diameter is the greatest distance between two of its points.
For network sizing, one can minimize the largest diameter over the horizon~\cite{xu2024gpu}. With the Euclidean norm in suitably scaled coordinates, this objective takes the form
\begin{equation}
  \begin{aligned}
  \operatorname{diam}(\mathcal R)&=\max_{x,y\in\mathcal R}\|x-y\|_2,\\
  J_{\mathrm{reach}}=\operatorname{diam}(A,B,K,E,X_0,H)
       &=\max_{0\leq k\leq H}\operatorname{diam}(\mathcal R_k).
  \end{aligned}
  \label{eq:diam-metric}
\end{equation}
If the design concerns only an output, one can instead measure \(\operatorname{diam}(P\mathcal R_k)\) with \(P\mathcal R_k=\mathcal Z(Pc_k,PG_k)\).
For a zonotope, central symmetry gives
\(\operatorname{diam}(\mathcal Z(c,G))=2\max_{\|\xi\|_\infty\leq1}\|G\xi\|_2\).
Indeed, two opposite maximizers attain twice the largest distance from the center, and the triangle inequality prevents any pair from being farther apart.
This expression also shows why diameter alone cannot establish containment.
Translating the center toward a boundary changes the test in \eqref{eq:reach-support} without changing the diameter.

\paragraph{A scalar example.}
Consider \(x[k+1]=x[k]+u[k]\) with feedback \(u[k]=-\tfrac12(x[k]+\varepsilon[k])\), \(x[0]=0\), and \(|\varepsilon[k]|\leq0.2\).
The closed loop has \(F=0.5\) and \(D=-0.5\).
If \(\mathcal R_k=[-r_k,r_k]\), then \(r_{k+1}=0.5r_k+0.1\).
Starting from zero, the first three radii are \(0.1\), \(0.15\), and \(0.175\).
Summing the geometric series gives \(r_k=0.2(1-2^{-k})\).
The reachable diameter approaches \(0.4\) even though the effect of each individual error decays.
Halving the error bound halves all of these radii.
In several dimensions, the benefit of improving a single estimate depends on the direction in which the error enters the dynamics.

\paragraph{A design problem.}
Suppose that several DNNs share one GPU, each estimating a different component of the state~\cite{xu2024gpu}.
For component \(i\), let \(j_i\) index a candidate network with computational cost \(c_{i,j_i}\) and error bound \(\delta_{i,j_i}\).
The choice \(\mathbf j=(j_1,\ldots,j_{n_x})\) determines the box \(E(\mathbf j)\) in \eqref{eq:interval-E}.
A budget \(C\) gives the allocation problem
\begin{equation}
  \min_{\mathbf j}\ \operatorname{diam}(A,B,K,E(\mathbf j),X_0,H)
   \qquad\text{subject to}\qquad
   \sum_{i=1}^{n_x} c_{i,j_i}\leq C .
  \label{eq:reach-allocation}
\end{equation}
This comparison holds the feedback law and update times fixed.
If a candidate changes when the estimate arrives, the corresponding delay must also enter the model.
This is the issue taken up in \cref{sec:eccontroller}.

When both path tracking and spread matter, one possible design objective is
\begin{equation}
  J_{\mathrm{comb}}=\lambda_{\mathrm{cte}}\,d^{\max}_{\mathrm{CTE}}
                  +\lambda_{\mathrm{reach}}\,J_{\mathrm{reach}},
  \label{eq:jcomb}
\end{equation}
where \(d^{\max}_{\mathrm{CTE}}\) denotes the maximum cross-track error in \eqref{eq:max-dev} for the evaluation trajectory.
Nonnegative weights account for the units and relative priorities of the two criteria.
Setting either weight to zero isolates the other criterion.
A term for cloud usage can be added when comparing invocation policies.
Any mandatory safety limit should remain an explicit constraint, since a lower weighted score can conceal a violation of one of its terms.

\subsection{Sensitivity of the Reachable Set to Estimation Error} \label{ssec:sensitivity}

Suppose that the budget permits an upgrade to just one of several networks.
Even if two upgrades reduce the corresponding estimation errors by the same fraction, their effects on the controlled output can be quite different.
For instance, a vehicle with a small heading error accumulates lateral displacement as it advances.
The distance traveled before the error is corrected therefore affects how much the heading estimate matters.
We can make this dependence precise using the error propagation in \eqref{eq:reach-unrolled}.

\subsubsection{How errors are amplified.}

An additive error at time \(j\) contributes \(D\varepsilon[j]\) to \(x[j+1]\).
After \(\ell\) further steps its contribution to the output at \(j+1+\ell\) is \(M_\ell\varepsilon[j]\), where
\begin{equation}
  M_\ell=P F^\ell D=U_\ell\Sigma_\ell V_\ell^\top .
  \label{eq:reach-svd}
\end{equation}
The right-hand side is the singular value decomposition (SVD).
The columns of \(V_\ell\) describe orthogonal directions in the space of estimation errors.
The corresponding columns of \(U_\ell\) describe directions in the output space.
Each singular value scales one input direction into its corresponding output direction.
Consequently, \(\max_{\|v\|_2=1}\|M_\ell v\|_2=\sigma_{\max}(M_\ell)\).
A right singular vector associated with this largest value identifies a most amplified combination of errors.

For an error confined to component \(i\), the direction is instead the coordinate vector \(e_i\), with a one in position \(i\) and zeros elsewhere.
Its maximum individual contribution has norm \(\delta_i\|M_\ell e_i\|_2\).
For example, if \(M_\ell=[\,2\ \ 1\,]\), the channel gains are \(2\) and \(1\), whereas the largest singular value is \(\sqrt{5}\) and the corresponding input direction is \((2,1)^\top/\sqrt{5}\).
If each channel can independently err by \(0.1\), the largest absolute output error from this pair at this instant is \(0.3\).
This distinction between a unit Euclidean ball and a box of componentwise errors explains why a single singular value does not in general give the reachable-set diameter.

\subsubsection{From sensitivity to a design decision.}

The allocation heuristic in~\cite{xu2024gpu} uses a related singular-value calculation for \emph{relative} measurement perturbations.
If the \(i\)-th measurement is multiplied by \(1+\eta\), the closed-loop matrix changes from \(F\) to
\begin{equation}
  F_i(\eta)=A+BK(I+\eta e_i e_i^\top)=F+\eta D e_i e_i^\top .
  \label{eq:reach-relative}
\end{equation}
Studying how its largest singular value changes when one measurement gain is perturbed provides a way to prioritize channels.
This is a proxy for the effect of the allocation.
The resulting candidate can be evaluated under the full error model by propagating its reachable sets and computing \eqref{eq:diam-metric}.

\Needspace{16\baselineskip}
\begin{wrapfigure}{r}{0.48\textwidth}
  \centering
  \includegraphics[width=\linewidth]{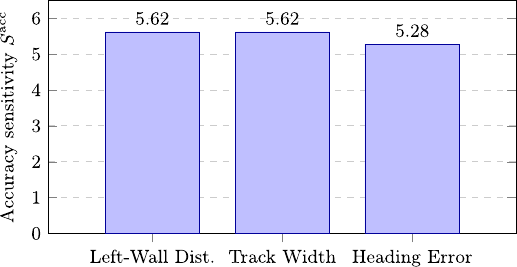}
  \caption{Accuracy-sensitivity scores for three LiDAR perception channels. Their interpretation depends on the objective, perturbation size and scaling of the channels.}
  \label{fig:sensitivity-svd}
\end{wrapfigure}
Another way to estimate sensitivity is to perturb the error level of one channel and evaluate the resulting change in a chosen closed-loop objective.
Dividing that change by the size of the perturbation gives a finite-difference estimate of the local sensitivity.
\Cref{ssec:rl} uses this idea to guide early exploration when deciding which channel to query.
The scores in \cref{fig:sensitivity-svd} illustrate how close the values for different channels can be.
Comparing components measured in meters and radians requires a consistent convention for the perturbations, such as changing each error bound by the same fraction of a reference scale.

A resource decision also depends on the accuracy gain and cost of an available upgrade.
Improving a moderately sensitive channel at little cost can be more useful than spending the entire budget on a small improvement to the most sensitive one.
The next section adds a further consideration.
When an improved estimate arrives late, its value depends on how the controller uses the information collected in the intervening time.
\finishwrap

\section{Edge-Cloud Hybrid CPS Controller Design} \label{sec:eccontroller}

Suppose a vehicle has begun to turn since the cloud last observed it. The cloud may have estimated the earlier heading very accurately. How should this information affect the steering command now? One possibility is to calculate a command from each estimate and specify when and for how long each command acts on the vehicle. Another is to use the steering history to predict the current heading from the earlier observation, combine that prediction with the local estimate, and calculate a single command. The distinction matters because the plant evolves both while the controller waits for information and while it applies an input.

\Cref{ssec:hybrid-control} develops the first approach by modeling the actuator signal over one sampling period. \Cref{ssec:blue} develops the second by following the estimation errors through prediction and fusion. \Cref{ssec:ecresults} reports a comparison of control strategies and discusses what can be concluded about the two design approaches. We begin with a cloud request for every sample. \Cref{sec:calling} subsequently relaxes this assumption.

\subsection{Controller Design for Edge-Cloud Hybrid CPS} \label{ssec:hybrid-control}

\subsubsection{From a sample time to an arrival time.}

In the controller designs of~\cite{zhu2025controllers,ganguli2025trading}, the edge and cloud process measurements of the same plant. Index each estimate by the time the sensor acquired its data. For a measurement taken at \(kh\), write
\begin{equation}
  u_E[k] = K_E\hat{x}_E[k], \qquad
  u_C[k] = K_C\hat{x}_C[k].
  \label{eq:channel-commands}
\end{equation}
Both commands have the dimension of the plant input. Each gain maps the corresponding estimate to that input. The actuator can use \(u_E[k]\) at \(kh+d_E\) and \(u_C[k]\) at \(kh+d_C\), where the delays include the processing needed to make the command available. We assume fixed delays, a pipeline that accepts new measurements every \(h\) seconds, and no dropped results. Unlike a controller that releases all outputs at a fixed period boundary under Logical Execution Time, the controller here can change its output as results arrive.

Initially assume \(0\leq d_E<h\) and \(d_E\leq d_C\). Write \(d_C=nh+\delta\), with \(n=\lfloor d_C/h\rfloor\) and \(0\leq\delta<h\). The cloud result that arrives during period \(k\) comes from sample \(k-n\), since
\[
   (k-n)h+d_C=kh+\delta.
\]
The integer \(n\) tells us which measurement the cloud used. The offset \(\delta\) tells us when its result becomes available within this period. To see why both matter, let \(h=20\,\mathrm{ms}\) and \(d_E=5\,\mathrm{ms}\). A cloud delay of \(47\,\mathrm{ms}\) gives \(n=2\) and \(\delta=7\,\mathrm{ms}\), so the current edge result comes first. Reducing the cloud delay to \(43\,\mathrm{ms}\) leaves \(n=2\) unchanged but makes the cloud result arrive first. In either case, the cloud result describes a measurement two samples older than the edge measurement.

\subsubsection{How an input applied for part of a period affects the next state.}

The effect of a command depends on when it acts. The continuous-time plant in \eqref{eq:lti-ct} gives the exact state at the next sampling instant for any piecewise constant input \(u\),
\begin{equation}
   x[k+1]=A x[k]+\int_0^h e^{A_c(h-s)} B_c\,u(kh+s)\,ds,
   \qquad A=e^{A_ch}.
   \label{eq:intra-period}
\end{equation}
Here \(s\) measures elapsed time since \(kh\). A command \(v\) held from offset \(a\) to offset \(b\) contributes \(G(a,b)v\), where
\begin{equation}
 G(a,b)=\int_a^b e^{A_c(h-s)}B_c\,ds
       =e^{A_c(h-b)}\int_0^{b-a}e^{A_c r}B_c\,dr,
 \qquad 0\leq a\leq b\leq h.
 \label{eq:phase-map}
\end{equation}
The integral on the right accumulates the effect of \(v\) up to time \(kh+b\). The factor to its left propagates that effect through the remaining \(h-b\) seconds. This factor explains why equal durations at different points in a period can produce different final states. As a check, \(G(0,h)=B\) in \eqref{eq:lti-dt}, and the contributions of adjacent intervals with the same command add to the contribution of their union.

Return to the example in \eqref{eq:double-integrator}, where position \(p\) and speed \(v\) obey \(\dot p=v\) and \(\dot v=u\). A constant acceleration \(u\) applied for the first half of the period contributes \(uh/2\) to the final speed and \(3uh^2/8\) to the final position. Applying it for the second half contributes the same speed change but only \(uh^2/8\) to position. The earlier acceleration leaves more time for the extra speed to affect the distance traveled. This same effect enters the tracking errors studied in \cref{sec:safety}.

\Needspace{14\baselineskip}
\subsubsection{Case 1. Both results arrive within the period.}

\begin{wrapfigure}{r}{0.54\textwidth}
  \centering
  \includegraphics[width=\linewidth]{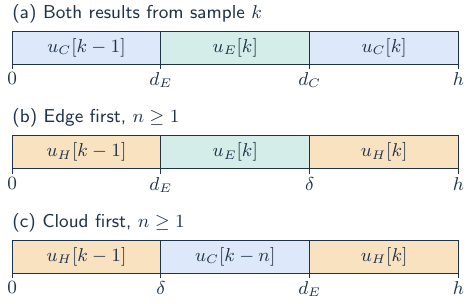}
  \caption{Actuator commands over one period. Time is measured from \(kh\). The intervals are schematic.}
  \label{fig:timing-diagrams}
\end{wrapfigure}

For \(d_E\leq d_C<h\), the two commands use the same sensor sample. In \cref{fig:timing-diagrams}(a), the actuator holds the previous cloud command until the new edge command arrives. It then uses the edge command until the more accurate cloud result becomes available and uses the new cloud command for the rest of the period. This is one possible actuation policy. Its benefit depends on how much useful control the edge can provide during the wait. For instance, when \(d_E=d_C\), the intermediate interval disappears and the policy simply switches between successive cloud commands.

\finishwrap
Let \(G_0=G(0,d_E)\), \(G_1=G(d_E,d_C)\), and \(G_2=G(d_C,h)\). Applying \eqref{eq:phase-map} once to each interval yields
\[
 x[k+1]=Ax[k]+G_0u_C[k-1]+G_1u_E[k]+G_2u_C[k].
\]
Even with exact knowledge of \(x[k]\), the initial segment of the actuator signal depends on an earlier command. To retain this information, use \(\operatorname{col}(\cdot)\) to stack column vectors and define \(z[k]=\operatorname{col}(x[k],u_C[k-1])\) and \(\mathbf u[k]=\operatorname{col}(u_E[k],u_C[k])\). Then
\begin{equation}
 z[k+1]=
 \underbrace{\begin{bmatrix}A&G_0\\0&0\end{bmatrix}}_{\Phi} z[k]
 +\underbrace{\begin{bmatrix}G_1&G_2\\0&I\end{bmatrix}}_{\Gamma}\mathbf u[k].
 \label{eq:aug-subperiod}
\end{equation}
The top row describes the physical plant. The bottom row copies \(u_C[k]\) into memory so that the correct command will be available at the beginning of the next period. This is the purpose of state augmentation.

\subsubsection{Case 2. The cloud spans several periods and the edge arrives first.}

For \(n\geq1\), the estimates refer to different samples. Replacing the new edge command outright with the older cloud command could discard useful information. Once both commands are available, consider the blend
\begin{equation}
 u_H[k]=\alpha u_E[k]+(1-\alpha)u_C[k-n],
 \qquad 0\leq\alpha\leq1.
 \label{eq:hybrid-law}
\end{equation}
The parameter \(\alpha\) gives the edge weight during the blended interval. The actuator begins the period by holding \(u_H[k-1]\). When \(d_E<\delta\), it applies \(u_E[k]\) from \(d_E\) to \(\delta\), then \(u_H[k]\) from \(\delta\) to \(h\), as shown in \cref{fig:timing-diagrams}(b). With \(G_0=G(0,d_E)\), \(G_1=G(d_E,\delta)\), and \(G_2=G(\delta,h)\), this gives
\begin{align}
 x[k+1]&=Ax[k]+G_0 u_H[k-1]+G_1 u_E[k]+G_2 u_H[k]\notag\\
       &=Ax[k]+G_0 u_H[k-1]
          +\underbrace{(G_1+\alpha G_2)}_{D_E}u_E[k]
          +\underbrace{(1-\alpha)G_2}_{D_C}u_C[k-n].
 \label{eq:aug-multiperiod-ef}
\end{align}
The edge command influences the plant twice, first by itself and then as part of the blend. The cloud command enters only through the last interval.

\subsubsection{Case 3. The cloud spans several periods and its result arrives first.}

When \(\delta<d_E\), a response to an older request arrives before the edge finishes its current inference. As shown in \cref{fig:timing-diagrams}(c), the actuator now uses the cloud command alone during the middle interval. Set \(G_0=G(0,\delta)\), \(G_1=G(\delta,d_E)\), and \(G_2=G(d_E,h)\). The roles of the two commands during the middle interval are reversed, so
\begin{align}
 x[k+1]&=Ax[k]+G_0 u_H[k-1]+G_1 u_C[k-n]+G_2 u_H[k]\notag\\
       &=Ax[k]+G_0 u_H[k-1]
         +\underbrace{\alpha G_2}_{D_E}u_E[k]
         +\underbrace{\bigl(G_1+(1-\alpha)G_2\bigr)}_{D_C}u_C[k-n].
 \label{eq:aug-multiperiod-cf}
\end{align}
If \(\delta=d_E\), the middle interval has zero length and the two expressions agree. If \(\delta=0\), the previous blend has no effect in the new period. More generally, if the edge delay also includes full periods, write \(d_E=\ell h+\eta\), \(0\leq\eta<h\). Use \(u_E[k-\ell]\) as the arriving edge command and compare \(\eta\) with \(\delta\). In particular, \(d_E=h\) means that the command from sample \(k-1\) arrives exactly at the start of period \(k\). For example, with \(d_E=h=20\,\mathrm{ms}\) and a total \(d_C=100\,\mathrm{ms}\), the edge and cloud results arrive together at \(kh\), but their timestamps are \((k-1)h\) and \((k-5)h\), respectively.

\subsubsection{Building a model that remembers the delay.}

In Cases 2 and 3 it is tempting to regard \(u_C[k-n]\) as a fresh decision variable at step \(k\). This would give the controller a choice at time \(k\) that is already determined by the earlier measurement and the cloud control law. Instead, we can explicitly track the pending commands. For clarity take \(d_E<h\) and write \(b[k]=u_H[k-1]\). Introduce an ordered queue
\[
 q_i[k]=u_C[k-n+i-1],\quad i=1,\ldots,n,\qquad
 z[k]=\operatorname{col}\bigl(x[k],b[k],q_1[k],\ldots,q_n[k]\bigr).
\]
The queue is a mathematical representation of the delay. It records commands by acquisition time, even though the edge cannot read a pending result until it arrives. The oldest command \(q_1[k]\) enters the actuator calculation this period. At the next step the rest move forward by one position, and the command associated with sample \(k\) enters at the back. With \(D_E,D_C\) from the appropriate arrival case, the complete update is
\begin{equation}
 \begin{aligned}
 x[k+1]&=Ax[k]+G_0 b[k]+D_Eu_E[k]+D_C q_1[k],\\
 b[k+1]&=\alpha u_E[k]+(1-\alpha)q_1[k],\\
 q_i[k+1]&=q_{i+1}[k],\qquad 1\leq i<n,\\
 q_n[k+1]&=u_C[k].
 \end{aligned}
 \label{eq:delay-queue}
\end{equation}
An edge delay of \(\ell\) full periods can be modeled by a second queue of length \(\ell\). The initial queue contents and held command must describe the startup policy. For example, the controller may use the edge alone until the first cloud result arrives and then initialize the hybrid model from that history.

The rows of \eqref{eq:delay-queue} specify the matrices in \(z[k+1]=\Phi z[k]+\Gamma\mathbf u[k]\) with \(\mathbf u[k]=\operatorname{col}(u_E[k],u_C[k])\). For \(n=1\), we can read the matrices directly from the three update equations,
\[
 \Phi=\begin{bmatrix}A&G_0&D_C\\0&0&(1-\alpha)I\\0&0&0\end{bmatrix},
 \qquad
 \Gamma=\begin{bmatrix}D_E&0\\\alpha I&0\\0&I\end{bmatrix}.
\]
The zero in the top right of \(\Gamma\) expresses causality. The cloud command derived from the current sample can enter memory at this step, but its first effect on the plant is in the next period.

\subsubsection{What a linear quadratic regulator optimizes.}

For a fixed timing pattern and a chosen mixing weight, the augmented model provides a starting point for linear quadratic regulator (LQR) design~\cite{lewis_optimal_2012}. To see which assumptions matter, begin with the ideal design problem in which the complete augmented state is observable and both entries of \(\mathbf u\) can be chosen freely. Extending the regulation cost in \eqref{eq:lqr-background} to these variables gives
\[
 J=\sum_{k=0}^{\infty}\bigl(z[k]^\top Q_z z[k]+\mathbf u[k]^\top R\mathbf u[k]\bigr),
 \qquad Q_z\succeq0,\quad R\succ0.
\]
The matrix \(Q_z\) can penalize errors in position or speed more heavily than deviations of the stored commands. The matrix \(R\) penalizes the two proposed commands. A cost on the actual actuator effort would instead account for their durations and their overlap in the blend.

If the remaining optimal cost from the next state is \(z[k+1]^\top P z[k+1]\), substitution of the augmented dynamics gives a quadratic expression in \(\mathbf u[k]\). Its minimizer is \(\mathbf u[k]=Kz[k]\). Matching the resulting minimum to \(z[k]^\top P z[k]\) gives
\begin{align}
 K &= -(R+\Gamma^\top P\Gamma)^{-1}\Gamma^\top P\Phi,\notag\\
 P &= Q_z+\Phi^\top P\Phi
      -\Phi^\top P\Gamma(R+\Gamma^\top P\Gamma)^{-1}\Gamma^\top P\Phi.
 \label{eq:delay-riccati}
\end{align}
Under stabilizability of \((\Phi,\Gamma)\) and detectability of \((Q_z^{1/2},\Phi)\), the stabilizing solution yields the optimal full-state feedback for this cost. These conditions require that unstable modes can be controlled and that the state penalty detects any unstable modes.

The information available to the deployed controller is more restricted. For instance, \eqref{eq:channel-commands} uses a separate estimate for each command and cannot depend on the contents of an unobserved queue. With exact measurements of the same state on both channels, this structure corresponds to a gain \(K_{\rm s}\) whose first block column is \(\operatorname{col}(K_E,K_C)\) and whose remaining blocks vanish. One can check a candidate structured design by computing the eigenvalues of \(\Phi+\Gamma K_{\rm s}\). For fixed delays they must all lie strictly inside the unit circle for nominal asymptotic stability. With additive estimation errors the update also contains the forcing term
\(\Gamma\operatorname{col}(K_E\varepsilon_E[k],K_C\varepsilon_C[k])\),
which links the design directly to the reachability calculation in \cref{ssec:reachable}. An unrestricted LQR solution is a useful benchmark. Implementing its gain requires access to the quantities it uses, or a suitable estimator and an analysis of the resulting feedback loop.

\subsubsection{Choosing the mixing weight and comparing strategies.}

Changing \(\alpha\) changes the dynamics in \eqref{eq:delay-queue}. For each candidate value one can design or tune feasible gains, check nominal stability, and compare tracking and safety under the assumed timing and errors. The Riccati equation optimizes the quadratic cost for a given model. It does not select \(\alpha\) to minimize trajectory RMSE. Even the endpoints of \eqref{eq:hybrid-law} require care. For instance, at \(\alpha=0\) in Case 2, the actuator still uses the edge while waiting for the cloud. A strictly cloud-only baseline must hold the last cloud command throughout that wait.

\begin{table}[tbp]
  \centering
  \caption{Selected delay and uncertainty settings and the strategy with the lowest reported mean RMSE~\cite{ganguli2025trading,xu2026building}. The delay count \(n\) is computed from the displayed \(d_C\) endpoints with \(h=20\,\mathrm{ms}\).}
  \label{tab:ec-strategy-map}
  \small\setlength{\tabcolsep}{8pt}
  \begin{tabular}{cccccl}
    \toprule
    \(d_E\) (s) & \(d_C\) (s) & \(\sigma_E\) & \(\sigma_C\) & \(n\) & Best strategy \\
    \midrule
    0.005 & 0.01--0.03 & 0.3 & 0.2 & 0--1 & Cloud-only \\
    0.005 & 0.04--0.50 & 0.3 & 0.2 & 2--25 & Hybrid \\
    0.01 & 0.01--0.05 & 0.7 & 0.3 & 0--2 & Cloud-only \\
    0.01 & 0.06--0.50 & 0.7 & 0.3 & 3--25 & Hybrid \\
    0.02 & 0.02--0.62 & 0.5 & 0.2 & 1--31 & Hybrid \\
    \bottomrule
  \end{tabular}
\end{table}

In the last row of \cref{tab:ec-strategy-map}, the reported delays of \(20\) to \(620\,\mathrm{ms}\) imply \(n=1\) to \(31\) by the floor formula. We use this range in place of the \(0\) to \(25\) printed in Table~11 of~\cite{xu2026building}, retaining the reported delays and strategy. The table illustrates why the choice depends on both accuracy and delay. In the first two rows the uncertainty parameters are fixed. Increasing the cloud delay from \(30\) to \(40\,\mathrm{ms}\) changes the preferred strategy from cloud-only to hybrid. The next two rows show a different crossover when the edge delay and uncertainty levels change. These are comparisons at the tested settings. They give no universal threshold in \(n\) at which every plant should switch strategies.

\subsection{Sensor Fusion via BLUE Estimation} \label{ssec:blue}

Consider a controller that already works well with a single estimate of the current state. Can we retain that controller and give it a better estimate? Two operations are needed. First, we must express both estimates at the same time and in the same coordinates. Second, we must decide how much information each contributes, including any uncertainty they share. The Best Linear Unbiased Estimator (BLUE) addresses the second operation once the first has been carried out.

\subsubsection{Predicting the current state from an earlier observation.}

Take the sample time \(kh\) as the common reference time. Suppose the edge result for \(k\) and the cloud result for \(k-n\) have both arrived. Under the fixed-delay model of \cref{ssec:hybrid-control} with \(d_E<h\), this happens at offset \(\max(d_E,\delta)\). The prediction below aligns the two sample timestamps. If the controller needs the state at the later actuation instant, it must also account for the remaining fraction of the period, as in \eqref{eq:intra-period}. Before a cloud result arrives, only already received observations may be used.

Start with the linear plant in \eqref{eq:lti-dt} and assume for the moment that each applied input is held for one full period. Repeated substitution gives the predicted state
\begin{equation}
 \hat{x}_2[k]=A^n\hat{x}_C[k-n]+
    \sum_{i=0}^{n-1}A^{n-1-i}B\,u[k-n+i].
 \label{eq:blue-linear-prediction}
\end{equation}
The first term describes how the earlier estimate evolves in the absence of inputs. The second reconstructs the effect of the actual controls applied since the measurement. For instance, with a two-period delay it equals \(ABu[k-2]+Bu[k-1]\). The earlier input acts through one more state transition than the later one. If the actuator switched during a period, replace the corresponding \(Bu\) term by the sum of the interval contributions in \eqref{eq:phase-map}. In both cases the predictor uses the recorded actuation history, including actions taken while the cloud was processing the measurement.

Vehicle motion can also be predicted with a nonlinear model. For example, a kinematic bicycle model represents the front and rear axles by two wheels. With wheelbase \(L\), heading \(\psi\), speed \(v\), and steering angle \(\varphi\), its yaw rate is \(v\tan(\varphi)/L\). This relation explains why an earlier heading estimate should be updated using the steering history, especially during a turn~\cite{murphy1994analysis}. Let \(f\) denote the discrete model in the chosen state coordinates. Write \(\xi_0=\hat{x}_C[k-n]\), \(u_j=u[k-n+j]\), and let \(F_j\) be the Jacobian of \(f\) with respect to its state at \((\xi_j,u_j)\). For \(j=0,\ldots,n-1\), the predictor and its first-order covariance update are
\begin{align}
 \xi_{j+1}&=f(\xi_j,u_j), \label{eq:blue-prop-state}\\
 P_2^{(j+1)}&=F_j P_2^{(j)}F_j^\top+Q. \label{eq:blue-prop-cov}
\end{align}
Here \(P_2^{(0)}=P_2\) describes the cloud estimation error at acquisition and \(Q\) now denotes the covariance of a zero-mean one-step disturbance uncorrelated with the preceding prediction error. The final prediction is \(\hat{x}_2=\xi_n\) with covariance \(P_2^{\rm prop}=P_2^{(n)}\). Propagation is exact for the linear covariance model under these assumptions. For nonlinear dynamics, linearization can introduce error and bias, particularly over long prediction horizons.

\subsubsection{How much information do the estimates share?}

Let \(e_1=\hat{x}_E[k]-x[k]\) and \(e_2^{(j)}=\xi_j-x[k-n+j]\). Even independently executed networks can make related errors if they observe similar sensor data or share a systematic modeling error. Define \(P_1=\operatorname{Cov}(e_1)\) and \(P_{12}^{(j)}=\operatorname{Cov}(e_1,e_2^{(j)})\). In this cross-covariance the first argument always refers to the edge estimate at the target time. If the prediction disturbance at each intermediate step is also uncorrelated with \(e_1\), the linearized cross-covariance update is
\begin{equation}
 P_{12}^{(j+1)}=P_{12}^{(j)}F_j^\top .
 \label{eq:blue-prop-cross}
\end{equation}
Only the cloud error is being propagated, which explains the single factor \(F_j^\top\). The initial cross-covariance \(P_{12}^{(0)}\) pairs the edge error at \(k\) with the cloud error at \(k-n\). A covariance measured from simultaneous outputs generally differs from this quantity. If disturbances and edge errors are correlated, the update must include their cross-covariance, or one can estimate the final cross-covariance directly from time-aligned prediction residuals.

\subsubsection{Deriving the BLUE weights.}

Write \(\hat{x}_1=\hat{x}_E[k]\), \(e_2=\hat{x}_2-x[k]\), and \(C=P_{12}^{(n)}\). For the derivation assume both aligned estimates are unbiased, meaning that their errors have zero mean. Any linear fusion rule that preserves an arbitrary common state has the form
\[
 \hat{x}(W)=(I-W)\hat{x}_1+W\hat{x}_2
           =\hat{x}_1-W(\hat{x}_1-\hat{x}_2).
\]
Because the weights sum to the identity, the error is \(e_1-W(e_1-e_2)\). The covariance of the difference is
\[
 \Sigma=\operatorname{Cov}(e_1-e_2)
       =P_1+P_2^{\rm prop}-C-C^\top .
\]
Expanding the covariance of the fused error gives
\[
 P(W)=P_1-(P_1-C)W^\top-W(P_1-C^\top)+W\Sigma W^\top .
\]
For \(\Sigma\) positive definite, completing the square yields
\begin{align}
 K_{\rm BLUE}&=(P_1-C)\Sigma^{-1}, \label{eq:blue-gain}\\
 \hat{x}_f&=\hat{x}_1-K_{\rm BLUE}(\hat{x}_1-\hat{x}_2), \label{eq:blue-fused}\\
 P_f&=P_1-K_{\rm BLUE}(P_1-C^\top), \label{eq:blue-cov}\\
 P(W)&=P_f+(W-K_{\rm BLUE})\Sigma(W-K_{\rm BLUE})^\top . \notag
\end{align}
The last term is positive semidefinite. Thus, for every direction \(a\), the variance of \(a^\top\hat{x}_f\) about the true value is no larger than with any other fixed linear unbiased weighting. Taking \(W=0\) and \(W=I\) gives \(P_f\preceq P_1\) and \(P_f\preceq P_2^{\rm prop}\). This conclusion requires the correct joint error statistics but does not require Gaussian errors. If the estimates are identical, their difference has zero covariance and \(\Sigma^{-1}\) does not exist. In that case the second estimate adds no information.

For a scalar example, suppose the independent edge and predicted cloud errors have variances \(4\) and \(1\), respectively. The cloud weight is \(4/(4+1)=0.8\), and the fused variance is \(0.8\). If additional prediction uncertainty increases the cloud variance to \(9\), its weight falls to \(4/13\). The accuracy of the cloud model at acquisition can remain unchanged even as its value to the controller diminishes. In several dimensions, the gain matrix can make a different adjustment for each component. Which of these adjustments matters most for tracking depends on how the dynamics amplify errors in each direction, as discussed in \cref{ssec:sensitivity}.

Correlation can matter even when both variances are known exactly. Suppose two scalar estimates each have variance \(\sigma^2\) and their errors have correlation \(\rho\). For \(-1<\rho<1\), symmetry gives equal weights. The variance of their average is \(\sigma^2(1+\rho)/2\). Independent errors therefore halve the variance, whereas a correlation of \(0.9\) leaves \(95\%\) of it. Treating the second pair as independent would give an overly optimistic assessment of the accuracy available to the controller.

\subsubsection{Calibration from recorded trajectories.}

A practical way to estimate the covariances is to record a trajectory with ground truth, timestamped outputs of both networks, and the applied controls. For a given age \(n\), replay the predictor on each available cloud sample and form the paired residual
\(r_i=\operatorname{col}(\hat{x}_E[i]-x[i],\hat{x}_2[i]-x[i])\).
For \(N>1\) such pairs, let \(\bar r\) be their sample mean. The sample covariance has block form
\[
 \frac{1}{N-1}\sum_i(r_i-\bar r)(r_i-\bar r)^\top
   =\begin{bmatrix}
       \widehat P_1 & \widehat C\\
       \widehat C^\top & \widehat P_2^{\rm prop}
     \end{bmatrix}.
\]
This direct calibration includes prediction errors at the specified age. Alternatively, the covariance recursion can start from raw cloud errors and the appropriate lagged cross-covariance, with \(Q\) estimated from one-step residuals \(x[i+1]-f(x[i],u[i])\). Using a directly calibrated prediction covariance and then adding the same process uncertainty again would count it twice. A persistent nonzero residual mean calls for bias correction and validation on separate trajectories. Changes in operating conditions can also affect the error statistics.

\Needspace{14\baselineskip}
\subsubsection{Implementation and evaluation.}

\begin{wrapfigure}{r}{0.48\textwidth}
  \centering
  \includegraphics[width=\linewidth]{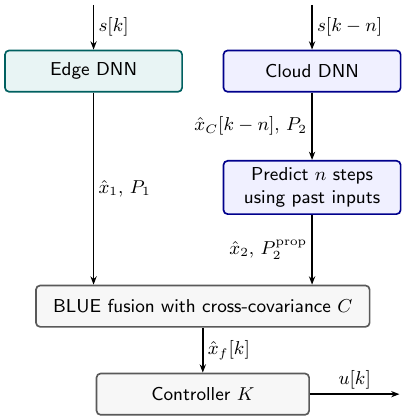}
  \caption{State prediction and BLUE fusion. The two outputs reaching the fusion block refer to the same sample time.}
  \label{fig:blue-fusion-block}
\end{wrapfigure}

\Cref{fig:blue-fusion-block} follows a pair of estimates from acquisition to actuation. Both models receive the sensor stream. At a given fusion step the edge result comes from the current sample, while the cloud branch uses an older sample and the stored input history. The controller then applies \(u[k]=K\hat{x}_f[k]\) in the sampled model.

To implement the fusion step, time-stamp each observation and keep a record of the inputs actually applied. When a reply arrives, retrieve the inputs since its time stamp and predict the state at the chosen fusion time. Select the error statistics for that prediction horizon. In numerical code one can solve \(\Sigma K_{\rm BLUE}^{\top}=(P_1-C)^{\top}\) directly, avoiding an explicit matrix inverse. A nearly singular \(\Sigma\) warrants checking whether the two estimates convey essentially the same information.

An evaluation can first compare edge, predicted cloud and fused estimates against a common ground-truth recording. Replaying the same drive isolates the estimation error. To measure the effect on steering, each estimator must then be allowed to influence the vehicle's trajectory through feedback. The resulting trajectories can differ even when the controller and initial conditions are identical.

\finishwrap
\Needspace{14\baselineskip}
\subsection{Experimental Evaluation} \label{ssec:ecresults}

\begin{wraptable}{r}{0.37\textwidth}
  \centering
  \caption{Mean relative RMSE for velocity regulation~\cite{ganguli2025trading,xu2026building}.}
  \label{tab:rtns-rmse}
  \small
  \begin{tabular}{lc}
    \toprule
    Control mode & RMSE \\
    \midrule
    Edge-only     & 113.57 \\
    Cloud-only    &  41.04 \\
    Hybrid        & \textbf{27.38} \\
    \bottomrule
  \end{tabular}
\end{wraptable}

\Cref{tab:rtns-rmse} compares the input-level strategies of \cref{ssec:hybrid-control} in a simulated F1Tenth velocity-regulation experiment~\cite{ganguli2025trading,xu2026building}. The controller regulates the speed of a moving vehicle toward zero. The study compares its speed trajectory with the ideal trajectory over \(500\) runs of \(1.5\,\mathrm{s}\) per strategy. The values use the relative RMSE convention of the source. The lane-following studies in \cref{sec:calling} use a different task and error measure.

The hybrid controller, with \(\alpha\) tuned empirically, reduced the reported mean error by approximately \(76\%\) relative to edge-only control and \(33\%\) relative to cloud-only control. For example, the latter reduction is \(1-27.38/41.04\). The comparison shows that the two channels can complement each other for this task. The delay sweep in \cref{tab:ec-strategy-map} also identifies settings in which cloud-only control performs better.

\finishwrap
\subsubsection{Comparison of the two approaches.}

The two designs address different optimization problems. The input-level approach determines how each command acts on the plant. Its augmented dynamics make it possible to study feedback gains, stability, and trajectory error for a specified arrival pattern. If the delay changes from period to period, a single fixed-delay model no longer describes every execution. Stability of each fixed mode alone need not imply stability under arbitrary switching~\cite{liberzon_switching_2003}.

The estimate-level approach can use the observed age of each cloud result to determine the prediction horizon, while retaining the same downstream feedback law. Its minimum-variance property concerns estimation under the stated assumptions. The RMSE comparison in \cref{tab:rtns-rmse} evaluates input blending and does not measure the benefit of BLUE fusion. Evaluating either design with selective cloud requests requires an additional step. We must specify which information remains available between responses and how its age affects subsequent control decisions. This is the subject of \cref{sec:calling}.

\section{Cloud Calling Strategies for Hybrid CPS} \label{sec:calling}

A controller that can use a delayed cloud estimate need not request one at every sampling instant~\cite{ganguli2025reducing,baykal2026cloud}. Consider a car following a straight stretch of track. If the local estimates are adequate and the steering command changes little, a second cloud estimate arriving soon after the first may have little effect on the car's path. As the car approaches a bend, a more accurate estimate of its heading may help the controller steer into the turn. Even then, the timing of the request matters. If the answer arrives after the car has negotiated the bend, the opportunity to improve that maneuver may have passed. A scheduler must decide whether to request information \emph{before} it can observe the benefit of using it.

\subsubsection{Requests, arrivals, and control updates.}
We distinguish three events at each control step. The edge may send a request, the controller may receive a reply to an earlier request, and the controller computes a command using the information available to it. Skipping a request leaves the local feedback loop running. A reply can arrive at a step at which no new request is sent. Conversely, sending a request does not immediately refresh the information available to the controller.

Index the steps by \(j\), reserving \(k\) in this section for the number of steps between periodic requests. Write \(a[j]=1\) if the scheduler sends a request at step \(j\) and \(a[j]=0\) otherwise. Suppose each request concerns the measurement taken when it is sent. If the most recent measurement represented in a cloud result available at the decision instant has time stamp \(s[j]\), its age in sampling periods is
\begin{equation}
  A[j]=j-s[j].
  \label{eq:calling-age}
\end{equation}
Here we use the largest measurement time stamp among the replies received so far, so a late reply to an older request cannot make the information less current. Before the first reply, the controller can rely on the edge alone. With sub-period arrivals, the precise choice of decision instant determines which replies are available, as in \cref{ssec:hybrid-control}.

\subsubsection{Measuring cost and tracking performance.}
Over \(H\) control steps, the \emph{cloud call rate} (CCR) is the fraction
\begin{equation}
  \mathrm{CCR}_H=\frac{1}{H}\sum_{j=0}^{H-1}a[j].
  \label{eq:calling-rate}
\end{equation}
The tables report this fraction as a percentage. For a sampling period \(h\), the mean request rate is \(\mathrm{CCR}_H/h\) per second. If every request and its reply together carry \(b\) bytes, the corresponding traffic per second averages \(b\,\mathrm{CCR}_H/h\) over complete transactions. Thus CCR is a useful measure of communication cost when the sampling period and message sizes are fixed. If different estimates require different payloads, one should count the actual bytes as well.

The physical cost can be measured in several ways. The root mean square error (RMSE) in \eqref{eq:rmse} aggregates tracking errors over a run. For lane following, let \(d_{\mathrm{CTE}}[j]\) denote the lateral distance to the centerline at step \(j\). The maximum cross-track error (CTE) attained during that run is
\begin{equation}
  D_H=\max_{0\leq j<H}|d_{\mathrm{CTE}}[j]|.
  \label{eq:calling-max-cte}
\end{equation}
Even for the same error signal, a single large excursion can contribute little to an average over a long run and still determine the maximum. Across repeated runs, the largest \emph{run RMSE}, the largest \emph{instantaneous CTE}, and the \emph{mean of the run maxima} answer different questions. An observed maximum describes the runs evaluated. A bound such as the one in \cref{ssec:deviation} must cover every execution admitted by the specified model.

A practical design question is how far the call rate can be reduced for an acceptable tracking error. We first examine periodic requests in \cref{ssec:static}. We then ask how a scheduler can use the signals already available at the edge to decide when to issue requests (\cref{ssec:prob}). Finally, \cref{ssec:rl} considers learning which estimate to request and when, using the effects of estimation error on the physical system to guide exploration.

\subsection{Static Periodic Policies} \label{ssec:static}

\subsubsection{Fixed-interval cloud invocation.}
A periodic scheduler issues a request at steps \(0,k,2k,\ldots\), where the integer \(k\geq 1\) is fixed in advance. For \(H\) steps beginning at zero, the number of calls is \(\lceil H/k\rceil\). The call rate approaches \(1/k\) as \(H\) grows. In particular, \(k=1\) queries the cloud at each step, whereas \(k=3\) reduces the long-run request rate by two thirds.

Suppose that every reply is available exactly \(d\) steps after its request and that the scheduler continues to query every \(k\) steps. After the first reply, the last available time stamp and the corresponding age are
\begin{equation}
  s[j]= k\left\lfloor\frac{j-d}{k}\right\rfloor,\qquad
  A[j]=d+\bigl((j-d)\bmod k\bigr),\qquad j\geq d.
  \label{eq:periodic-age}
\end{equation}
Indeed, a request made at \(qk\) can contribute at step \(j\) only if \(qk+d\leq j\). Taking the largest such integer \(q\) gives the first expression, and subtracting the time stamp from \(j\) gives the second. With \(k=3\) and \(d=2\), for example, replies arrive at steps \(2,5,8,\ldots\), and the age cycles through \(2,3,4\). Even a newly received estimate is two steps old. Increasing \(k\) by one increases the peak age by one step and the mean age over a cycle by half a step.

One can also work backwards from a freshness requirement. Suppose the controller can tolerate a measurement age of at most \(A_{\max}\) steps and the communication budget permits a long-run call fraction of at most \(c\), where \(0<c\leq 1\). The peak age is \(d+k-1\). Combining the age limit with \(1/k\leq c\) gives
\[
   \left\lceil 1/c\right\rceil \leq k \leq A_{\max}-d+1 .
\]
For \(d=2\), \(A_{\max}=4\) and \(c=0.4\), only \(k=3\) satisfies both constraints. Increasing the delay by one step leaves no feasible periodic interval. This calculation assumes a known age limit. Deciding whether that limit suffices for tracking still requires a model of the controller and plant.

\Needspace{15\baselineskip}
\begin{wraptable}{r}{0.51\textwidth}
  \centering
  \caption{Run RMSE statistics for periodic invocation on the F1Tenth benchmark~\cite{ganguli2025reducing}. SD denotes standard deviation. A dash denotes an unreported value.}
  \label{tab:cloud-offline}
  \small\setlength{\tabcolsep}{4pt}\renewcommand{\arraystretch}{1.12}
  \begin{tabular}{@{}lrrr@{}}
    \toprule
    Strategy & SD & Max & Mean \\
    \midrule
    Edge only & 0.0068 & 0.0638 & 0.0294 \\
    Cloud only & 0.0044 & 0.0520 & 0.0309 \\
    \midrule
    \(k=1\) & -- & -- & 0.0309 \\
    \(k=2\) & 0.0056 & 0.0485 & 0.0184 \\
    \(k=3\) & 0.0057 & 0.0626 & \textbf{0.0164} \\
    \(k=4\) & 0.0091 & 0.0883 & 0.0217 \\
    \(k=5\) & 0.0351 & 1.0404 & 0.0532 \\
    \bottomrule
  \end{tabular}
\end{wraptable}

The periodic scheme in \cref{tab:cloud-offline} holds the most recently received cloud contribution \(u_C^{\mathrm{hold}}\) between replies and uses local information for intervening corrections. The held quantity is a control input. A controller that instead predicts a cloud estimate forward, as in \cref{ssec:blue}, can update its prediction even while the underlying measurement ages. Thus the same request schedule can produce different trajectories under different control laws.

The F1Tenth simulations~\cite{ganguli2025reducing} illustrate why the choice of statistic matters. Among the intervals tested, \(k=3\) gives the smallest mean RMSE, \(0.0164\), compared with \(0.0309\) for a request at every step. Yet \(k=2\) has a smaller maximum run RMSE than \(k=3\), namely \(0.0485\) versus \(0.0626\). A designer concerned with the poorest observed run could therefore prefer the more frequent schedule even though its mean RMSE is slightly higher.
\finishwrap

\Needspace{15\baselineskip}
\begin{wrapfigure}{r}{0.46\textwidth}
  \centering
  \includegraphics[width=\linewidth]{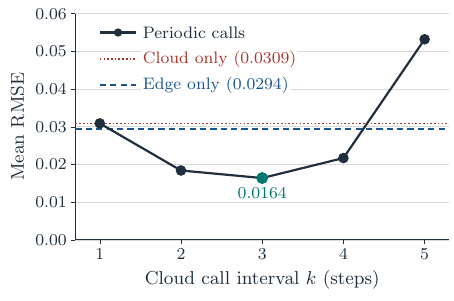}
  \caption{Mean RMSE for the tested call intervals~\cite{ganguli2025reducing}. The dashed and dotted lines give the edge-only and cloud-only baselines, respectively.}
  \label{fig:cloud-offline-rmse}
\end{wrapfigure}

\Cref{fig:cloud-offline-rmse} shows that increasing the interval from three to four steps raises the mean error, although it remains below the always-call value. At five steps the mean exceeds both single-channel baselines, and the largest observed run RMSE is \(1.0404\). The longer interval allows older information to influence more control updates. These statistics alone cannot establish that this effect caused the large error or that the closed loop is unstable.

\subsubsection{Why the timing of a call matters.}
Two schedules with the same interval can place their requests at different points along a track. Suppose a useful correction must arrive by step \(j^\star\). In the fixed-delay example above, a request sent after \(j^\star-d\) will miss that opportunity. A periodic schedule can devote several calls to a straight section of track and leave a long gap just before a turn. This motivates using the evolving perception and control signals to decide when to call.
\finishwrap

\subsection{Probabilistic Invocation Policies} \label{ssec:prob}

\subsubsection{Bernoulli scheduler.}
A useful baseline separates the effect of changing the mean call rate from the effect of choosing particular times to call. At each step, independently draw
\begin{equation}
  a[j]\sim\operatorname{Bernoulli}(p),\qquad
  \Pr\{a[j]=1\}=p,\qquad 0\leq p\leq 1.
  \label{eq:bernoulli}
\end{equation}
The number of calls in \(H\) steps has a binomial distribution. Consequently, \(\mathbb{E}[\mathrm{CCR}_H]=p\) and \(\operatorname{Var}(\mathrm{CCR}_H)=p(1-p)/H\). A specified block of \(L\) steps contains no call with probability \((1-p)^L\). At \(p=0.4\), the chance of no request in a particular five-step window is \(0.6^5\), or about \(7.8\%\). For \(0<p<1\), every finite gap is possible, however small its probability. A deterministic schedule with two evenly distributed calls per five steps would have the same average rate and a gap of at most three steps between requests.

\subsubsection{Bernoulli scheduling with a guard.}
To limit long gaps, let \(g[j]\) count the consecutive steps without a request immediately preceding step \(j\). Set \(g[0]=0\) and let \(G\) be the maximum number of consecutive omissions allowed. A guarded scheduler uses the rule
\begin{equation}
  a[j]=
  \begin{cases}
    1, & g[j]=G,\\
    b[j], & g[j]<G,
  \end{cases}
  \qquad b[j]\sim\operatorname{Bernoulli}(p),\qquad
  g[j+1]=(1-a[j])(g[j]+1).
  \label{eq:bernoulli-guard}
\end{equation}
A call resets the counter to zero. With \(G=2\), two omissions force a call at the third step, so every window of \(G+1\) steps contains at least one request. In the terminology of \cref{ssec:sspace}, the \((1,G+1)\) constraint here applies to the sequence of \emph{requests}. Every step can still produce a local control update.

Forced calls raise the average call rate. To see by how much in this idealized model, let \(T\) be the number of steps from one call to the next. With independent draws, \(T\) lies between \(1\) and \(G+1\), and \(T>\ell\) requires \(\ell\) consecutive unsuccessful draws for \(0\leq\ell\leq G\). The mean interval and long-run call rate are therefore
\begin{equation}
  \mathbb{E}[T]=\sum_{\ell=0}^{G}\Pr\{T>\ell\}
               =\sum_{\ell=0}^{G}(1-p)^\ell,\qquad
  \mathrm{CCR}_{\infty}=\frac{1}{\mathbb{E}[T]}.
  \label{eq:guard-rate}
\end{equation}
The reciprocal follows because each complete interval accounts for one new request. Even when \(p=0\), the guard generates one request every \(G+1\) steps.

To bound age, one must also bound delivery time. If every request is served within \(d_{\max}\) steps, then at step \(j\) all requests issued by \(j-d_{\max}\) have returned. At least one request was issued in the \(G+1\) steps ending there, so after initialization \(A[j]\leq d_{\max}+G\). This argument requires delivery and time stamps. To obtain a trajectory bound, the analysis must further account for the controller's use of these replies and the errors in both estimates.

\subsubsection{Shift-Response Policy (SRP).}
A fixed probability treats a quiet straight and a tight turn alike. The Shift-Response Policy uses two signals available on the vehicle. It measures how much the edge perception features \(f^E_j\in\mathbb{R}^3\) have changed and how strongly the controller has responded. The increments are
\begin{equation}
  \Delta f_j=f^E_j-f^E_{j-1},\qquad
  \Delta u_j=u_j-u_{j-1}.
  \label{eq:srp-increments}
\end{equation}
Here \(u_j\) is the command already available when the decision is made. A reply to the request under consideration cannot be used in forming that command.

Raw differences are difficult to compare across quantities measured in meters, radians, or actuator units. SRP divides each increment by a running scale for that component, with a small positive floor to avoid division by zero. The scales \(\sigma^f_j\) and \(\sigma^u_j\) use exponentially weighted histories over a time scale tied to the cloud latency. For illustration, if a component usually changes by \(0.02\) per step, a change of \(0.10\) has a normalized magnitude of five. The same \(0.10\) change would be unremarkable in a component whose usual change is \(0.20\).

For example, one way to maintain a running scale for a scalar increment \(\delta_j\) is to update a mean square \(v_j\) as
\[
  v_j=(1-\eta)v_{j-1}+\eta\,\delta_j^2,\qquad
  \sigma_j=\sqrt{v_j},\qquad 0<\eta<1.
\]
An observation made \(\ell\) steps earlier then has weight \(\eta(1-\eta)^\ell\) in \(v_j\). A smaller \(\eta\) makes the scale less responsive to the most recent samples. This example illustrates how a scheduler can compare an increment with recent history while retaining just one statistic per component.

Let \(I_j\) and \(E_j\) denote the resulting nonnegative magnitudes of the normalized feature and command changes, respectively. SRP uses their product and compares it with its recent baseline \(B_{j-1}\),
\begin{equation}
  S_j=I_j E_j,\qquad R_j=\frac{S_j}{B_{j-1}+\varepsilon},
  \qquad p_j=\phi_{\theta}(R_j),\qquad 0\leq p_j\leq 1.
  \label{eq:srp-score}
\end{equation}
Here \(\varepsilon>0\) regularizes the ratio, and \(\phi_{\theta}\) denotes the policy's threshold-dependent mapping to a probability. The product gives a high score when a large change in perception coincides with a large change in control. If a feature changes abruptly but the controller barely reacts, the response factor suppresses the score. The score indicates when new information may be valuable even if the vehicle's true tracking error is unavailable.

The scheduler draws a Bernoulli decision with probability \(p_j\). A further safeguard forces a request if no cloud update has arrived for a prescribed number \(n_{\max}\) of latency windows. This safeguard monitors \emph{replies}, whereas \eqref{eq:bernoulli-guard} counts steps without a \emph{request}. The variant SRP-o scores each sample using the scales and baseline available before incorporating that sample. An unusually large increment thus cannot increase its own normalizing scale.

\subsubsection{Reading the communication--tracking tradeoff.}
\Cref{tab:srp-results} compares measured request rates and peak tracking errors. A Bayesian neural network (BNN) with Monte Carlo dropout supplies an uncertainty-based baseline. Repeated predictions with different dropout masks give an indication of how much the prediction changes with the sampled network. This is a different signal from the change over time measured by SRP.

\begin{table}[htbp]
  \centering
  \caption{F1Tenth call rates and observed maximum CTE. The guarded row uses the reported guard parameter \(m\). The smallest entry in each metric is in bold.}
  \label{tab:srp-results}
  \small
  \begin{tabular}{@{}lrr@{}}
    \toprule
    Strategy & CCR (\%) & Max CTE (cm) \\
    \midrule
    Always call & 100.0 & 62.191 \\
    Bernoulli (\(p=0.40\)) & 40.26 & 52.75 \\
    Bernoulli with guard (\(p=0.15,\ m=2\)) & 42.22 & 51.96 \\
    BNN (Monte Carlo dropout) & 15.857 & \textbf{49.921} \\
    SRP & 4.367 & 53.067 \\
    SRP-o & \textbf{4.289} & 53.458 \\
    \bottomrule
  \end{tabular}
\end{table}

\Needspace{16\baselineskip}
\begin{wrapfigure}{r}{0.48\textwidth}
  \centering
  \includegraphics[width=\linewidth]{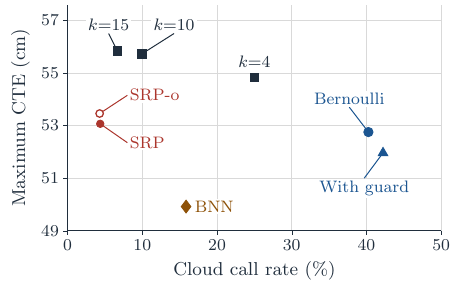}
  \caption{Observed call rate and peak CTE for probabilistic policies, with selected periodic schedules for comparison. The axes are linear.}
  \label{fig:srp-ccr-cte}
\end{wrapfigure}

\Cref{fig:srp-ccr-cte} shows how a communication budget changes the preferred design. Among the policies in \cref{tab:srp-results}, the BNN has the smallest reported maximum CTE. Moving from the BNN to SRP lowers the call rate by \(15.857-4.367=11.490\) percentage points, a relative reduction of about \(72.5\%\). The observed maximum CTE increases by \(53.067-49.921=3.146\)~cm. Whether this difference is acceptable depends on the clearance available to the vehicle. A budget allowing requests on at most \(5\%\) of steps on average would admit both measured SRP variants and exclude the other tabulated operating points.

The table retains the experimental guard setting \(m=2\). The measured call rate of \(42.22\%\) should be distinguished from the long-run rate in \eqref{eq:guard-rate}. For instance, setting \(G=2\) and \(p=0.15\) in that model gives \(1/(1+0.85+0.85^2)\approx38.87\%\). Interpreting the difference requires knowing how the experimental guard counts steps and how long each run lasts.

The guarded Bernoulli policy has a slightly smaller maximum CTE than the unguarded policy in the table and a slightly higher measured call rate. Their underlying probabilities also differ, so the two rows do not isolate the effect of the guard. A controlled comparison would match the call rates and evaluate both rules under the same driving and delay conditions.
\finishwrap

\subsection{RL-Based Calling Policies} \label{ssec:rl}

\subsubsection{Learning the value of a request.}
The SRP threshold determines how readily a change in the observed signals leads to a request. Reinforcement learning (RL) offers a way to use the subsequent behavior of the vehicle to learn a decision rule. In particular, it can distinguish requests for different components of the state. An accurate heading estimate might be valuable as the vehicle turns, while a recently refreshed estimate of track width might provide little additional information.

Let \(P\) be the number of perception channels that can be queried individually. The action \(c[j]\in\{0,1,\ldots,P\}\) requests channel \(i\) when \(c[j]=i>0\) and skips the call when \(c[j]=0\). Thus \(a[j]=\mathbf{1}_{\{c[j]\ne 0\}}\) in \eqref{eq:calling-rate}. The scheduling observation includes information about the plant state, the available edge and cloud estimates, and the age of each cloud estimate. For a physical implementation, the state information used for a decision must be measurable or estimated at that instant. Ground truth available in simulation can be used separately to evaluate a decision.

Why should the agent look beyond the current step? A request can affect tracking only after the result has arrived and the resulting input has moved the vehicle. For example, a conventional finite-horizon RL objective for a policy \(\pi\) is
\begin{equation}
  J_\pi=\mathbb{E}_\pi\!\left[\sum_{j=0}^{H-1}\gamma^j r[j]\right],
  \qquad 0<\gamma\leq 1,
  \label{eq:calling-return}
\end{equation}
where \(r[j]\) is the reward and \(\gamma\) discounts later rewards. Maximizing this expected return allows the consequences of a request to influence earlier decisions during learning. The horizon must be long enough for those consequences to occur. The next two steps in the design identify which errors matter most to the plant and how to use an estimate while it ages.

\subsubsection{Accuracy and delay sensitivity.}
Let \(\mathcal{J}(\boldsymbol{\varepsilon})\) denote a closed-loop error measure for which larger values are worse, with \(\varepsilon_i\) the uncertainty level in channel \(i\). To estimate the effect of degrading one channel, evaluate the same closed loop with just that uncertainty increased by \(\Delta_i>0\). With \(e_i\) the \(i\)-th coordinate vector, the finite difference is
\begin{equation}
  S^{\mathrm{acc}}_i =
  \frac{\mathcal{J}(\boldsymbol{\varepsilon}+\Delta_i e_i)
        -\mathcal{J}(\boldsymbol{\varepsilon})}{\Delta_i}.
  \label{eq:calling-acc-sensitivity}
\end{equation}
A large positive value means that a small increase in error in channel \(i\) has a substantial physical cost under the conditions tested. Matching the initial conditions and disturbances in the two evaluations helps distinguish this cost from run-to-run variation. Comparable perturbations require a choice of scale for each channel. For example, changing the units of a distance from meters to centimeters should not by itself change the priority assigned to that estimate.

The singular value analysis of \cref{ssec:sensitivity} examines how a linear model amplifies directions of uncertainty. Here we perturb one uncertainty parameter at a time and measure the change in a chosen objective over closed-loop runs. Both methods use the dynamics to guide allocation, but they need not produce identical rankings.

The value of a cloud estimate also depends on how rapidly the corresponding quantity changes. For channel values \(y_i[j]\) recorded along a trajectory, a proxy for delay sensitivity is
\begin{equation}
  S^{\mathrm{del}}_i \simeq \sigma_{\mathrm{proc},i}
  =\operatorname{std}_j\bigl(y_i[j]-y_i[j-1]\bigr).
  \label{eq:calling-delay-sensitivity}
\end{equation}
This statistic measures variation in one-step changes. It can miss systematic motion. For example, a signal increasing by exactly the same amount each step has zero increment variance even though a held sample drifts steadily away from the current value. Prediction using a model of the motion, as in \cref{ssec:blue}, can account for such a trend.

\subsubsection{Age-dependent blending.}
Consider a single channel \(i\). Let \(A_i[j]\) be its age as in \eqref{eq:calling-age}, measured from the time stamp of the most recent available cloud measurement. Sending a new request does not reset that age. Suppose the local estimate has error variance \(V_E=\sigma_{E,i}^2\) and the cloud estimate initially has error variance \(\sigma_{C,i}^2\). If each elapsed step adds an independent, zero-mean prediction error with variance \(\sigma_{\mathrm{proc},i}^2\), independent also of the initial error, then the cloud error variance at age \(A\) is
\[
  V_C(A)=\sigma_{C,i}^2+A\,\sigma_{\mathrm{proc},i}^2.
\]
This approximation uses the one-step variability in \eqref{eq:calling-delay-sensitivity} as a model of residual uncertainty. Validation mean squared errors estimate the initial variances when the estimation errors have zero mean.

For two unbiased estimates of the same present quantity with uncorrelated errors, give the cloud estimate weight \(w\) and the edge estimate weight \(1-w\). The fused error variance is
\[
  V_f(w)=(1-w)^2 V_E+w^2 V_C(A).
\]
The derivative \(-2(1-w)V_E+2w V_C(A)\) vanishes at the minimum whenever \(V_E+V_C(A)>0\). The resulting \emph{cloud} weight is
\begin{equation}
  w_{C,i}(A_i[j])=
  \frac{\sigma^2_{E,i}}
  {\sigma^2_{E,i}+\sigma^2_{C,i}+A_i[j]\,\sigma^2_{\mathrm{proc},i}}.
  \label{eq:age-blend}
\end{equation}
The subscript \(C\) distinguishes this weight on a state estimate from the input mixing parameter in \cref{ssec:hybrid-control}. For a fresh cloud estimate whose variance is a quarter of the edge variance, the weight is \(1/(1+1/4)=0.8\). Once the accumulated uncertainty raises the cloud variance to the edge variance, the two weights are equal. When the channels have correlated errors or coupled dynamics, \cref{ssec:blue} explains how to retain the full covariance information. The scalar rule illustrates why a scheduler can change tracking behavior simply by changing the ages of the available estimates.

\subsubsection{Guiding early exploration with a sensitivity prior.}
The baseline agent, denoted \emph{RL Simple}, receives the reward
\begin{equation}
  r_{\mathrm{simple}}[j]=-d_{\mathrm{CTE}}[j]^2.
  \label{eq:rl-naive}
\end{equation}
This choice penalizes large excursions quadratically. Early in training, the agent must discover how querying individual channels affects this reward. The sensitivity calculation in \eqref{eq:calling-acc-sensitivity} provides a starting preference. Given comparable, dimensionless sensitivity scores \(z_i\) from that calculation, softmax normalization assigns the weights
\[
  w_i^{\mathrm{acc}}=\frac{\exp(z_i)}{\sum_{\ell=1}^P\exp(z_\ell)}.
\]
These weights sum to one and favor channels with greater estimated physical impact. They enter the training reward as a temporary bonus for requesting a channel. Writing \(t\) for the cumulative training step and \(j\) for the step within a run, the modified reward is
\begin{equation}
  r[j]=-d_{\mathrm{CTE}}[j]^2+
  \beta(t)\sum_{i=1}^{P}\mathbf{1}_{\{c[j]=i\}}w_i^{\mathrm{acc}},
  \qquad
  \beta(t)=\beta_0\max\!\left\{0,1-\frac{t}{T_{\mathrm{anneal}}}\right\}.
  \label{eq:rl-reward}
\end{equation}
Only the requested channel contributes to the sum. A skipped call earns zero bonus. For \(\beta_0>0\) the preference is strongest initially and decreases linearly to zero over \(T_{\mathrm{anneal}}>0\) training steps. Thereafter both agents use the same reward. The difference lies in the experience accumulated while learning which requests are useful.

One could also construct a fixed ranking from normalized accuracy and delay scores \(w_i^{\mathrm{acc}}\) and \(w_i^{\mathrm{del}}\), for example by forming
\begin{equation}
  m^{\mathrm{sum}}_i=\lambda_a w^{\mathrm{acc}}_i-\lambda_d w^{\mathrm{del}}_i,
  \qquad
  m^{\mathrm{ratio}}_i=\frac{w^{\mathrm{acc}}_i}{\varepsilon+w^{\mathrm{del}}_i}.
  \label{eq:merged-scores}
\end{equation}
Here \(\lambda_a,\lambda_d\geq0\) and \(\varepsilon>0\). Both choices favor important estimates that retain their value over time. The reported agent uses only accuracy sensitivity in the bonus. The actual age enters the observations and the blending rule in \eqref{eq:age-blend}, allowing the policy to respond to variations in delay.

The final reward in \eqref{eq:rl-naive} contains no explicit charge for a request. Minimizing cumulative squared tracking error need not minimize either the number of requests or the largest excursion. A communication budget could be imposed separately, or a term \(-\lambda a[j]\), with \(\lambda>0\), could charge for each request. These are alternative design objectives. The following experiment evaluates the effect of the sensitivity prior on tracking.

\Needspace{12\baselineskip}
\subsubsection{Simulation results.}
\begin{wraptable}{r}{0.47\textwidth}
  \centering
  \caption{Mean of the maximum CTE per run (m) at two added round-trip delays.}
  \label{tab:rl-results}
  \small\setlength{\tabcolsep}{4pt}\renewcommand{\arraystretch}{1.12}
  \begin{tabular}{@{}lrr@{}}
    \toprule
    Training & \(0\,\mathrm{ms}\) & \(100\,\mathrm{ms}\) \\
    \midrule
    No prior & 0.497 & 0.471 \\
    Sensitivity prior & \textbf{0.357} & \textbf{0.375} \\
    \bottomrule
  \end{tabular}
\end{wraptable}

For each simulated run we first take the maximum in \eqref{eq:calling-max-cte} and then average these maxima over the runs. Each column of \cref{tab:rl-results} compares the two training strategies at a fixed added delay. With no added delay the mean falls from \(0.497\) to \(0.357\)~m, a reduction of \((0.497-0.357)/0.497\approx28.2\%\). With \(100\,\mathrm{ms}\) of added delay the corresponding reduction is \((0.471-0.375)/0.471\approx20.4\%\). These values quantify the tracking improvement in the simulations. The table does not report the agents' call rates, so it cannot establish how much communication either agent saves.
\finishwrap

\Needspace{16\baselineskip}
\subsubsection{Comparing policies under a common metric.}
\begin{wrapfigure}{r}{0.48\textwidth}
  \centering
  \includegraphics[width=\linewidth]{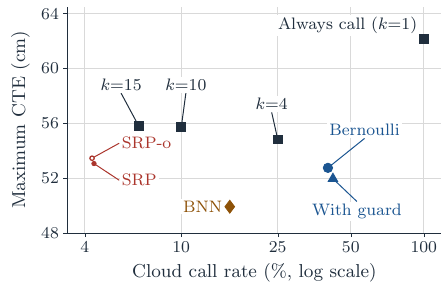}
  \caption{Periodic and probabilistic policies on a logarithmic call-rate axis. Each point reports the observed peak CTE in centimeters.}
  \label{fig:calling-comparison}
\end{wrapfigure}

\Cref{fig:calling-comparison} compares the policies for which both CCR and maximum CTE are available. The logarithmic horizontal scale makes multiplicative changes in call rate easy to read. For example, the four-step periodic schedule uses approximately one quarter as many calls as the always-call schedule. Its measured maximum CTE is \(54.830\)~cm, compared with \(62.191\)~cm for the latter. SRP achieves \(53.067\)~cm at a call rate of \(4.367\%\). This comparison uses the CTE measurements plotted in the figure. The separate RMSE statistics of \cref{tab:cloud-offline} cannot be converted into these peak distances.
\finishwrap

The choice of a policy therefore begins with a physical requirement and a resource budget. Measurements can help identify promising candidates. To establish that a candidate meets a safety requirement over a specified horizon, one must characterize the request and arrival patterns it permits, model how the controller responds to the resulting information ages, and check the corresponding trajectories against the admissible region. This brings the scheduling decision back to the analysis in \cref{sec:safety}.

\section{Concluding Remarks} \label{sec:conclusion}

For a vehicle approaching a bend, a more accurate estimate of heading is valuable only if the controller can use it in time to influence the turn. This observation links the three design questions studied in the paper. The physical specification tells us how much deviation we can tolerate. The controller determines how errors and delays translate into motion. The invocation policy determines which observations are available when a correction is needed.

\paragraph{From a physical requirement to a choice of model.}
A useful first step is to specify the output to be protected, a permissible region and a time horizon. Given a model of the plant and a response to missed deadlines, \textsc{BoundedRuns}~\cite{hobbs2022safety} can bound the deviation over the timing sequences admitted by an automaton. When the main uncertainty is in perception, propagating a bounded error set identifies states the plant may reach. The diameter of the reachable set measures spread, and containment in the admissible region supplies the safety check. Studying the influence of individual state estimates can then guide model sizing under a shared computational budget~\cite{xu2024gpu}. A change in model size that changes the arrival time also calls for a fresh timing analysis.

\paragraph{From an arrival time to a control decision.}
The augmented models in \cref{ssec:hybrid-control} account for the time during which each command acts on the plant~\cite{zhu2025controllers,ganguli2025trading}. A fixed delay and mixing weight specify a model for feedback design. The available information determines which feedback gains can be implemented. In the velocity-regulation example, combining the two inputs reduced the reported mean relative RMSE by about \(33\%\) compared with cloud-only control. Other settings favored cloud-only control. A different design combines estimates before computing a command. Prediction aligns their time stamps, and BLUE uses the joint error covariance to minimize estimation variance among linear unbiased combinations. The effect of that improvement on tracking depends on the downstream controller.

\paragraph{From a control decision to a request policy.}
Once local feedback can operate between replies, communication becomes a design variable. Among the periodic schedules tested, an interval of three steps gave the smallest mean run RMSE. The Shift-Response Policy uses changes in local perception features and control commands to adapt the request probability. In the reported comparison it called the cloud on \(4.367\%\) of steps, compared with \(15.857\%\) for the Bayesian neural network baseline, with an increase of about \(3.15\,\mathrm{cm}\) in observed peak cross-track error. The learning experiment asked a different question. Guiding early exploration with accuracy sensitivity reduced the mean of the run maxima by about \(28\%\) with no added delay and \(20\%\) with \(100\,\mathrm{ms}\) of added delay. These are simulation comparisons at the specified operating points.

\paragraph{Open questions.}
A central challenge is to obtain a safety bound for an adaptive policy whose decisions depend on the trajectory itself. A request changes which estimate may arrive later, the controller acts on that information, and the resulting motion affects the next request. One approach is to augment the plant model with the requests still in transit, the age of each available estimate and the state of any guard. Bounds on service time and estimation error would then restrict the possible transitions. A probabilistic model of service and invocation would require a corresponding statement about the probability of satisfying the physical requirement.

A second challenge arises when several robots share a server. One robot's request can delay a correction needed by another. The sensitivity of each loop and the remaining time before a correction loses its value provide two quantities to investigate when assigning priorities. On the estimation side, changing network conditions and perception errors call for methods to update prediction and cross-covariance estimates online. Finally, hardware experiments with measured delays and independently recorded ground truth would help determine how well the learned policies and their sensitivity rankings transfer from simulation to deployment.

\bibliographystyle{ieeetr-etal}
\pdfbookmark[1]{References}{references}
\bibliography{references}
\end{document}